\documentclass[twocolumn]{aastex701}

\shorttitle{cosmic filament profiles}
\shortauthors{Luan, Zhu, Yang, Yu, Wang, \& Feng.}

\begin{document}

\title{Impact of Baryonic feedback on Cosmic Filament Profiles}

\author[0009-0001-6592-6467]{Tian-Cheng Luan}
\affil{School of Physics and Astronomy, Sun Yat-Sen University, Zhuhai campus, No. 2, Daxue Road \\
Zhuhai, Guangdong, 519082, China}
\affil{CSST Science Center for the Guangdong-Hong Kong-Macau Greater Bay Area, Daxue Road 2, 519082, Zhuhai, China}
\email{dingdluan@gmail.com}

\author[0000-0002-1189-2855]{Weishan Zhu}
\email[show]{zhuwshan5@mail.sysu.edu.cn}
\affil{School of Physics and Astronomy, Sun Yat-Sen University, Zhuhai campus, No. 2, Daxue Road \\
Zhuhai, Guangdong, 519082, China}
\affil{CSST Science Center for the Guangdong-Hong Kong-Macau Greater Bay Area, Daxue Road 2, 519082, Zhuhai, China}

\author{Qi-Rui Yang}
\affil{School of Physics and Astronomy, Sun Yat-Sen University, Zhuhai campus, No. 2, Daxue Road \\
Zhuhai, Guangdong, 519082, China}
\affil{CSST Science Center for the Guangdong-Hong Kong-Macau Greater Bay Area, Daxue Road 2, 519082, Zhuhai, China}
\email{yangqr8@mail3.sysu.edu.cn}

\author{Guang-Yao Yu}
\affil{School of Physics and Astronomy, Sun Yat-Sen University, Zhuhai campus, No. 2, Daxue Road \\
Zhuhai, Guangdong, 519082, China}
\affil{CSST Science Center for the Guangdong-Hong Kong-Macau Greater Bay Area, Daxue Road 2, 519082, Zhuhai, China}
\email{yugy9@mail2.sysu.edu.cn}

\author[0000-0002-2472-6485]{Xin Wang}
\affil{School of Physics and Astronomy, Sun Yat-Sen University, Zhuhai campus, No. 2, Daxue Road \\
Zhuhai, Guangdong, 519082, China}
\affil{CSST Science Center for the Guangdong-Hong Kong-Macau Greater Bay Area, Daxue Road 2, 519082, Zhuhai, China}
\email{wangxin35@mail.sysu.edu.cn}

\author{Long-Long Feng}
\affil{School of Physics and Astronomy, Sun Yat-Sen University, Zhuhai campus, No. 2, Daxue Road \\
Zhuhai, Guangdong, 519082, China}
\affil{CSST Science Center for the Guangdong-Hong Kong-Macau Greater Bay Area, Daxue Road 2, 519082, Zhuhai, China}
\email{flonglong@mail.sysu.edu.cn}

\begin{abstract}
Baryonic feedback plays a crucial role in cosmic structure formation, yet its impact on galaxy evolution and the distribution of baryons on scales below $\sim10\,\rm Mpc$ remains uncertain. Cosmic filaments provide a natural laboratory for investigating these effects. We compare matched filament segments in Illustris-1 and TNG100-1 at $z=0$, 1, and 2. The simulations share nearly identical initial conditions but adopt different baryonic models, which enables us to isolate the effects of their different feedback prescriptions on filament profiles. We define the characteristic filament width, $R_{\rm DM}$, as the radius where the dark matter (DM) density first falls below the cosmic mean. The dark matter profiles are remarkably similar across two simulations, with matched widths agreeing to within $\sim0.01$ dex. Scaling radii by the DM width reveals approximate self-similarity in the outer DM profiles, together with the outer gas profiles at $z=1$ and 2. In contrast, gas properties diverge toward $z=0$: TNG retains approximately twice as much gas in filament interiors, whereas Illustris filaments generally are hotter, have higher thermal pressures, and are more metal-rich. These differences persist after excluding halo-bound material. The neutral-hydrogen comparison further reveals larger neutral-gas reservoirs in Illustris subhalos, highlighting the different effects of the two models on diffuse and galaxy-associated gas. Finally, we develop a method for estimating DM filament widths from galaxy counts. Our results demonstrate the potential of cosmic filaments to distinguish between baryonic feedback models.
\end{abstract}


\section{Introduction}
\label{sec:introduction}

Theoretical studies over the past several decades (e.g., \citealt{1970A&A.....5...84Z,BondKofmanPogosyan1996,2008LNP...740..335V,CautunEtAl2014}) have established that anisotropic gravitational collapse organizes matter on megaparsec scales into the cosmic web. Within this network, filaments connect dark matter (DM) halos and channel gas toward galaxies and clusters. This large-scale structure has been confirmed by galaxy redshift surveys (e.g., \citealt{1986ApJ...302L...1D,2003astro.ph..6581C,2014MNRAS.438..177A,TempelEtAl2014,laigle2025euclid}).

Two important questions in galaxy formation and cosmology are closely linked to cosmic filaments. First, a substantial fraction of the Universe's ordinary matter remains unaccounted for in observational inventories of galaxies, galaxy clusters, and the intergalactic medium at low redshift, giving rise to the cosmic missing-baryon problem. Cosmic filaments are expected to host much of this diffuse, ionized gas reservoir (\citealt{1999ApJ...514....1C,2001ApJ...552..473D,HaiderEtAl2016,ZhuFeng2017,MartizziEtAl2019,GalarragaEspinosaEtAl2021}). Second, the extent to which stellar and active galactic nucleus (AGN) feedback heats and redistributes gas from galaxies and their host halos into the surrounding megaparsec-scale environment remains poorly constrained (e.g., \citealt{2017ARA&A..55...59N,2023ARA&A..61..473C}). This redistribution shapes both galaxy evolution and the large-scale distribution of matter. As the bridges connecting galaxies and halos to the diffuse intergalactic medium, cosmic filaments therefore provide a natural testbed for investigating baryonic feedback across multiple scales.

The value of cosmic filaments as a testbed is underscored by an emerging tension between observational constraints on different scales. State-of-the-art simulations such as IllustrisTNG reproduce many observed galaxy population statistics better than the original Illustris model, largely owing to revised black hole feedback in the low-accretion regime \citep{NelsonEtAl2018}. However, stacked Atacama Cosmology Telescope (ACT) kinetic Sunyaev--Zel'dovich (kSZ) measurements around Dark Energy Spectroscopic Instrument (DESI) luminous red galaxies reveal extended gas distributions well beyond halo virial radii. These measurements are better matched by the more ejective AGN feedback model in Illustris-1 than by those in TNG300, FLAMINGO, and BAHAMAS (\citealt{HadzhiyskaEtAl2025LRG,2025PhRvD.112j3512R,2026MNRAS.550g1314B}).

Similarly, joint constraints from X-ray gas fractions, kSZ profiles, and galaxy--galaxy lensing suggest more efficient gas expulsion from groups and clusters than predicted by many state-of-the-art simulations, although the inferred suppression of the matter power spectrum depends sensitively on the assumed gas distribution and combination of observational probes \citep{SiegelEtAl2026}. Together, these findings raise a fundamental question: can feedback models that reproduce galaxy-scale observations also account for baryon redistribution across the cosmic web, and can complementary observations of filaments help test and constrain these models?

Multi-wavelength observations are increasingly making cosmic filaments accessible as probes of baryonic physics on megaparsec scales. Three-dimensional filament networks can be reconstructed from galaxy redshift surveys \citep{TempelEtAl2014}, while complementary observations probe different components of the filamentary matter distribution: total matter through weak gravitational lensing \citep{EppsHudson2017}; warm-hot ionized gas through the thermal Sunyaev--Zel'dovich (tSZ) effect and soft X-ray emission \citep{deGraaffEtAl2019,TanimuraEtAl2022,ZhangEtAl2024,2026JCAP...02..065L}; free-electron column densities through localized fast radio bursts (FRBs; \citealt{2020Natur.581..391M,MoEtAl2025}); and cooler neutral gas through Ly$\alpha$ absorption and $\mathrm{H\,I}$ 21\,cm emission \citep{WakkerEtAl2015,TramonteEtAl2019,BaconEtAl2021}.

However, translating these observations into quantitative constraints on missing baryons and feedback remains challenging. Different probes measure projected signals with distinct dependencies on gas density, temperature, metallicity, and velocity, making their inferred radial distributions inherently different. Recovering three-dimensional gas profiles and baryon budgets therefore requires assumptions about filament geometry, width, and gas and electron distributions. Previous studies have relied largely on simplified analytical models or profiles from individual cosmological simulations (e.g., \citealt{CautunEtAl2014,2019MNRAS.486..981G,GalarragaEspinosaEtAl2021,2021A&A...646A.156T,ZhuZhangFeng2021,YangEtAl2025,XuEtAl2026}). Yet simulated profiles depend on the adopted feedback model and may introduce systematic biases when used to interpret observations. Differences in filament identification and spine reconstruction can further complicate comparisons between studies (\citealt{ZakharovaEtAl2023,2024ApJ...970..177H}).

Robustly interpreting filament observations and using them to constrain baryon content and baryonic feedback requires understanding how different feedback models shape filament properties. \citet{BaheJablonka2025} compared filaments identified by \texttt{DisPerSE} in the DM fields of EAGLE and TNG100 at $z=0$ and 2, finding substantial scatter in filament widths and complex internal gas structures. However, because the simulations have different initial conditions, this comparison primarily probes differences between their overall filament populations. It cannot isolate how individual filaments respond to changes in baryonic physics, as differences in the initial phases also produce differences in the underlying large-scale structure.

Illustris-1 and TNG100-1 provide a well-suited pair for addressing this limitation. They share the same large-scale initial phases, comparable periodic volumes ($\sim75\,h^{-1}\,\mathrm{cMpc}$), similar mass resolution, and the moving-mesh code \texttt{AREPO} \citep{Springel2010,Vogelsberger2014,Pillepich2018}, but adopt substantially different prescriptions for stellar winds, chemical evolution, and black-hole feedback; TNG also includes magnetohydrodynamics \citep{Weinberger2017,Pillepich2018}. By matching individual filament segments one-to-one, we control for differences in the underlying structures and can more directly assess how the two baryonic models affect their DM and gas properties. Some contributions from finite-volume effects and minor cosmological and numerical differences nevertheless remain.

Building on \citet{YangEtAl2025}, we use \texttt{DisPerSE} to identify filament skeletons traced by galaxies with $M_\star>10^9\,M_\odot$ in Illustris-1 and TNG100-1, match individual segments one-to-one, and investigate how baryonic physics shapes filament properties. We compare the DM and gas density profiles using both the full and halo-excluded matter distribution, and examine stellar density together with the gas temperature, thermal pressure, and metallicity profiles. We also measure the characteristic filament width, $R_{\rm DM}$, defined as the radius at which the annular DM density first falls to the cosmic mean, and test whether rescaling radii by this width reveals self-similar profiles. We also investigate the neutral hydrogen distribution and develop a galaxy-count based estimator for $R_{\rm DM}$.

The paper is organized as follows. Sections~\ref{sec:data} and \ref{sec:methods} describe the simulations, filament catalogs, segment matching, and radial measurements. Section~\ref{sec:results} presents the radial matter and gas-property profiles, the paired filament widths, the width-scaled profiles, and the galaxy-count based filament width estimator. Sections~\ref{sec:discussion} and \ref{sec:conclusions} discuss the physical and observational implications and summarize our findings. Unless stated otherwise, all distances are comoving.

\section{Simulations and Filament Catalogs}
\label{sec:simulations}
\label{sec:data}

\subsection{Illustris-1 and TNG100-1}
\label{sec:sims}

We analyze the cosmological hydrodynamical simulations Illustris-1 and TNG100-1 (hereafter Illustris and TNG, respectively) \citep{Vogelsberger2014,Pillepich2018}. The DM particle mass is $6.26\times 10^6\,M_\odot$ in Illustris and $7.46\times 10^6\,M_\odot$ in TNG. We analyze snapshots 135, 85, and 68 in Illustris and snapshots 99, 50, and 33 in TNG, corresponding to $z=0, 1,$ and $2$. The two simulations adopt slightly different cosmological parameters: $(h, \Omega_{\rm m}, \Omega_{\rm b}) = (0.704, 0.2726, 0.0456)$ in Illustris and $(0.6774, 0.3089, 0.0486)$ in TNG. 

When converting simulation box coordinates $(x, y, z)$ into comoving distances (in units of $\mathrm{ckpc}$ or $\mathrm{cMpc}$), we use each simulation's respective dimensionless Hubble parameter $h$. To account for the difference in background matter and baryon densities, we normalize the DM, gas, and stellar density profiles by the comoving cosmic mean DM and baryon densities of each simulation,
\begin{equation}
 \bar\rho_{\rm DM}=\rho_{{\rm crit},0}(\Omega_{\rm m}-\Omega_{\rm b}),
 \qquad
 \bar\rho_{\rm b}=\rho_{{\rm crit},0}\Omega_{\rm b},
 \label{eq:fil19-mean-densities}
\end{equation}
where $\rho_{{\rm crit},0}$ is the present-day critical density. As noted in Section~\ref{sec:introduction}, differences in background cosmology, numerical implementation, and baryonic physics all enter the cross-simulation comparison.

\subsection{Cosmic web classification and full filament catalog}
\label{sec:skeleton}

We use \texttt{SUBFIND} galaxies with stellar mass $M_\star > 10^9\,M_\odot$ as tracers of the cosmic web, additionally requiring \texttt{SubhaloFlag = 1} in TNG to exclude non-cosmological fragments. Stellar masses and particle counts of tracer galaxies include only genuine star particles with positive formation times, excluding temporary wind particles. Across all three redshifts analyzed in this work, every selected tracer galaxy contains at least $797$ genuine star particles in TNG and $\ge 923$ in Illustris, and is therefore well resolved.

To construct a continuous density field, we deposit the stellar masses of the tracer galaxies onto a $256^3$ uniform grid via cloud-in-cell (CIC) assignment and smooth the field with a one-cell Gaussian kernel ($\sigma = 0.293\,h^{-1}\,\mathrm{cMpc}$). We then apply \texttt{DisPerSE} \citep{Sousbie2011} with a $4\sigma$ persistence threshold to extract the three-dimensional filament skeleton. The skeleton extraction is performed with non-periodic boundary conditions, and boundary-affected skeleton segments are removed using \texttt{skelconv -rmBoundary}. When subsequently collecting particles, halos, and galaxies around the retained segments, we apply the periodic boundary conditions of the simulation box. Using a local-segment decomposition similar to that of \citet{YangEtAl2025}, we divide the filament skeletons into straight local segments with endpoint-to-endpoint geometric length $L_{\rm seg}$ in the range $1.5 < L_{\rm seg}/(h^{-1}\,\mathrm{cMpc}) < 2.5$. Each local segment serves as the basic unit for our radial profile and width measurements. At each redshift, all such segments in one simulation form its full filament segment sample.

\begin{figure*}[!tp]
\centering
\includegraphics[width=\textwidth,height=.77\textheight,keepaspectratio]{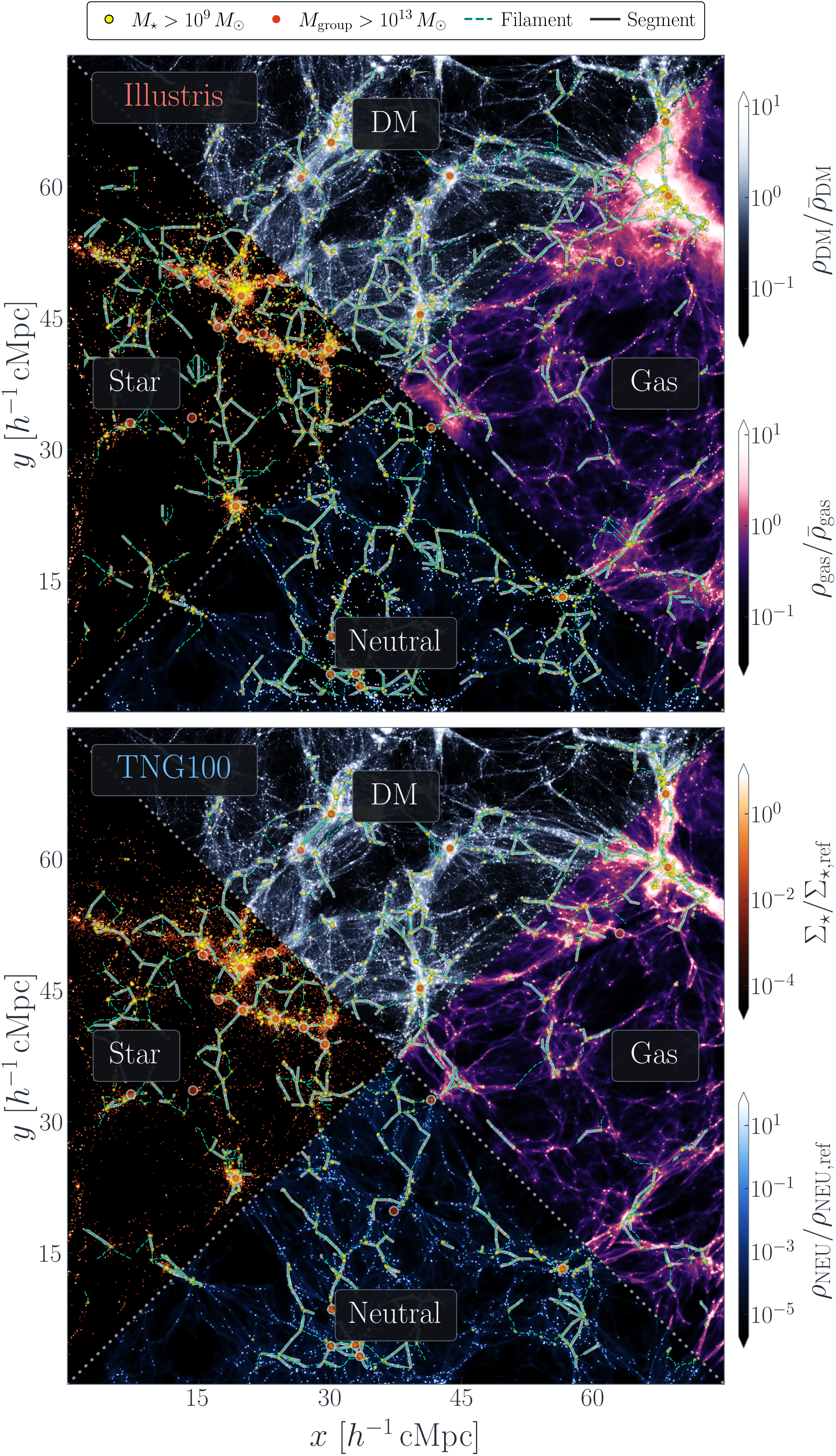}
\caption{Matter distributions and filament skeletons in a $5\,h^{-1}\,\mathrm{cMpc}$-thick slice at $z=0$ in Illustris (top) and TNG100 (bottom). Within each panel, four triangular sectors separated by dotted diagonal boundaries display the projected distributions of dark matter (DM, top), total gas (Gas, right), total neutral hydrogen (Neutral, bottom, comprising both atomic and molecular hydrogen), and stellar surface density (Star, left) across the same spatial volume. Each field shares a common logarithmic color bar on the right: DM and gas densities ($\rho_{\rm DM}/\bar\rho_{\rm DM}$ and $\rho_{\rm gas}/\bar\rho_{\rm gas}$) are normalized by their respective simulation box means, while stellar surface density ($\Sigma_\star/\Sigma_{\star,{\rm ref}}$) and total neutral hydrogen density ($\rho_{\rm NEU}/\rho_{\rm NEU,ref}$) are normalized by common reference values: the arithmetic mean of the slice-averaged stellar surface densities and of the box-averaged neutral hydrogen densities of the two simulations, respectively. Overlaid in both panels are tracer galaxies with $M_\star > 10^9\,M_\odot$ (yellow circles), massive FoF groups with $M_{\rm group} > 10^{13}\,M_\odot$ (red circles), the continuous \texttt{DisPerSE} filament skeletons (cyan dashed curves), and the straight local segments used for profile measurements (white solid segments; shown in dark gray in the top legend for visibility).}
\label{fig:filament-overview}
\end{figure*}

Figure~\ref{fig:filament-overview} shows the reconstructed filament skeletons and local segments at $z=0$ within a common $5\,h^{-1}\,\mathrm{cMpc}$-thick slice of Illustris (top) and TNG (bottom), overlaid on the projected distributions of DM, gas, stars, and total neutral hydrogen density $\rho_{\rm NEU}$ (labeled Neutral, comprising both atomic and molecular hydrogen). Sharing the same initial phases, the two simulations produce very similar large-scale cosmic web structures and DM backbones, whereas differences between the two models are already visible in the distributions of gas, stars, and neutral hydrogen.

\subsection{Segment axes and matter selections}
\label{sec:masks}

\begin{figure*}[!tp]
\centering
\includegraphics[width=\textwidth,height=.69\textheight,keepaspectratio]{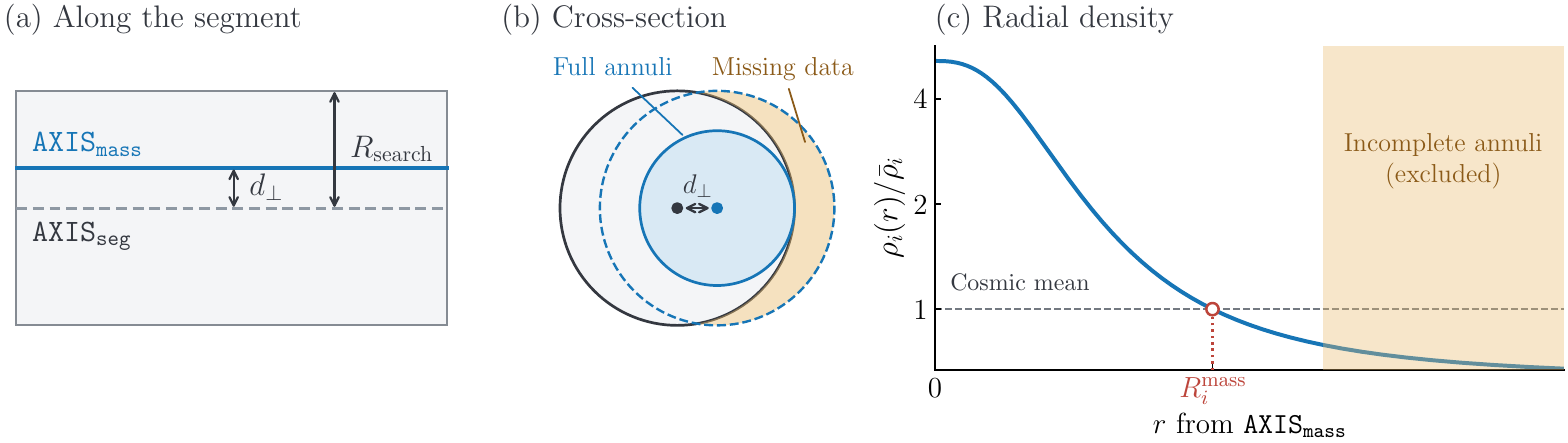}
\caption{Schematic illustration of the local cylindrical geometry and filament width measurement. Panel (a) shows the longitudinal view along the segment: particles and cells are collected within a cylinder of radius $R_{\rm search}$ centered on the geometric segment axis $\mathtt{AXIS}_{\mathtt{seg}}$ (gray dashed line), and translating $\mathtt{AXIS}_{\mathtt{seg}}$ parallel to itself through the transverse center of mass of component $i$ defines the component mass axis $\mathtt{AXIS}_{\mathtt{mass}}$ (blue solid line) at an offset $d_\perp$. Panel (b) shows the transverse cross-section: concentric shells around $\mathtt{AXIS}_{\mathtt{mass}}$ with outer radius $r_{j,+} \le R_{\rm search} - d_\perp$ are fully enclosed within this cylinder (light-blue region), whereas shells extending beyond the extraction boundary (yellow crescent) suffer from missing data and are excluded. Panel (c) illustrates the normalized radial density profile $\rho_i(r)/\bar\rho_i$ measured from $\mathtt{AXIS}_{\mathtt{mass}}$: the characteristic width $R_i^{\rm mass}$ is marked by the red circle where the profile first crosses unity, while incomplete outer annuli (yellow region) are discarded. Panels (b) and (c) illustrate the measurement around the displaced mass axis $\mathtt{AXIS}_{\mathtt{mass}}$; the same first-crossing width definition also applies around the centered geometric axis $\mathtt{AXIS}_{\mathtt{seg}}$, for which $d_\perp = 0$ and all annuli inside $R_{\rm search}$ are complete.}
\label{fig:width-method}
\end{figure*}

\begin{figure*}[!tp]
\centering
\includegraphics[width=\textwidth,height=.69\textheight,keepaspectratio]{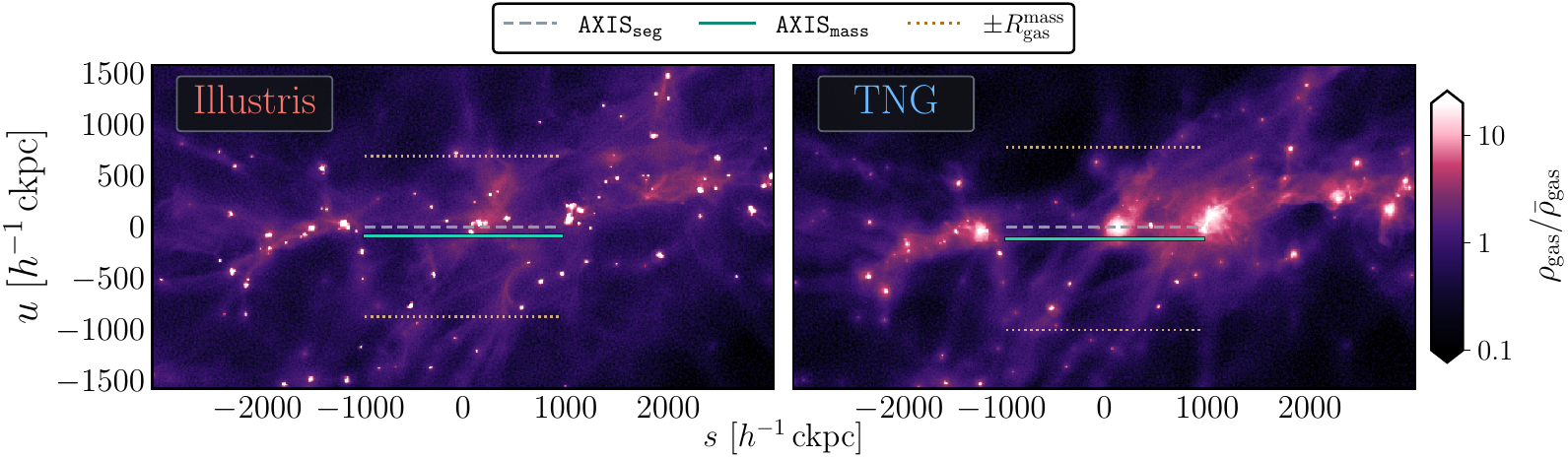}
\caption{Projected gas overdensity ($\rho_{\rm gas}/\bar\rho_{\rm gas}$, within a $7.75\,h^{-1}\,\mathrm{cMpc}$-deep slice) around a representative strictly matched filament segment pair at $z=0$ in Illustris (left) and TNG (right). The local coordinate frame is centered on the segment midpoint, with $s$ along the segment axis and $u$ in the transverse direction. In each panel, the gray dashed line marks the geometric segment axis ($\mathtt{AXIS}_{\mathtt{seg}}$), the cyan solid line marks the parallel gas mass-centroid axis ($\mathtt{AXIS}_{\mathtt{mass}}$), and the gold dotted lines indicate the three-dimensional valid gas width $\pm R_{\rm gas}^{\rm mass}$ determined from the complete-annulus first-crossing criterion of Sections~\ref{sec:profiles_method}--\ref{sec:width_method}.}
\label{fig:matched-segment-example}
\end{figure*}

Once the local segments are defined from the galaxy-traced skeleton, we set up a local coordinate frame for each segment distinct from the global simulation box coordinates $(x, y, z)$. The straight line connecting the two three-dimensional segment endpoints defines the geometric segment axis, $\mathtt{AXIS}_{\mathtt{seg}}$ (gray dashed line in Figures~\ref{fig:width-method}a and \ref{fig:matched-segment-example}), with longitudinal coordinate $s \in [-L_{\rm seg}/2, L_{\rm seg}/2]$ centered on the segment midpoint (where $L_{\rm seg}$ is that segment's geometric length) and transverse coordinate $u$ in two-dimensional projections. Around $\mathtt{AXIS}_{\mathtt{seg}}$, we extract all particles and gas cells within a cylinder of fixed radius $R_{\rm search} = 2\,h^{-1}\,\mathrm{cMpc}$ and length $L_{\rm seg}$.

Within this fixed cylinder, we define two matter selections for measuring radial profiles. The \emph{Raw} selection includes all DM particles, gas cells, and star particles within the cylinder, whereas the \emph{Diffuse} selection excludes all matter gravitationally bound to friends-of-friends (FoF) halos with $M_{\rm halo}>10^{10}\,M_\odot$, while retaining lower-mass halos and unbound gas. Both selections use the same segment cylinder (and hence the same $L_{\rm seg}$) and are normalized by the same cosmic mean densities (Equation~\ref{eq:fil19-mean-densities}). We use \emph{Unbound} specifically to denote matter not assigned to any resolved \texttt{SUBFIND} subhalo; thus, the \emph{Diffuse} selection is not restricted to unbound matter and can include material bound to lower-mass halos.

Because the galaxy-traced skeleton may be slightly offset from the local mass centroid of the continuous matter distribution, we additionally define a component-specific mass-centroid axis, $\mathtt{AXIS}_{\mathtt{mass}}$, for each of the three matter components (DM, gas, and stars) in each material selection. Specifically, for each component $i$, we calculate the mass-weighted position of its particles or cells within this cylinder, projected onto the plane perpendicular to $\mathtt{AXIS}_{\mathtt{seg}}$:
\begin{equation}
 \mathbf{r}_{\perp,{\rm cm}}^{(i)} = \frac{\sum_k m_k\,\mathbf{r}_{\perp,k}}{\sum_k m_k},
 \label{eq:fil19-transverse-centroid}
\end{equation}
where $m_k$ is the particle or cell mass and $\mathbf{r}_{\perp,k}$ is its transverse displacement from $\mathtt{AXIS}_{\mathtt{seg}}$. We then translate $\mathtt{AXIS}_{\mathtt{seg}}$ parallel to itself so that it passes through this centroid, thereby defining $\mathtt{AXIS}_{\mathtt{mass}}$ (blue solid line in Figure~\ref{fig:width-method}a; cyan solid line in Figure~\ref{fig:matched-segment-example}). This axis is offset from the geometric segment axis by $d_\perp=|\mathbf{r}_{\perp,{\rm cm}}^{(i)}|$, while retaining the same direction and longitudinal span, $L_{\rm seg}$.

The gas and stellar mass axes can be offset from the DM mass axis. We quantify these offsets relative to each segment's Raw DM width, defined as the radius at which the DM density (including matter bound to halos), measured outward from the DM mass axis, first falls to the cosmic mean DM density. At $z=0$, the median gas--DM axis separation is $5.9\%$ of the DM width in TNG and $18.7\%$ in Illustris. By $z=2$, the gas and DM axes nearly coincide, with median separations of just $1.0\%$ in TNG and $0.6\%$ in Illustris (Appendix~\ref{app:centering_support}).

\subsection{Cross-simulation filament segment matching}
\label{sec:matching}

The shared initial phases enable us to match corresponding local filament segments one-to-one between Illustris and TNG at each redshift. We first identify candidate pairs satisfying three criteria: a midpoint separation of $d_{\rm seg} \le 2000\,h^{-1}\,\mathrm{ckpc}$, an acute angle between their unoriented axes of $\Delta\theta \le 30^\circ$, and a segment-length ratio of $1/2 \le q_L \equiv L_{\rm seg}^{\rm Illustris}/L_{\rm seg}^{\rm TNG} \le 2$. We then rank the candidates using the dimensionless matching score
\begin{equation}
 Q=\frac{d_{\rm seg}}{2000\,h^{-1}\,\mathrm{ckpc}}
   +\frac{\Delta\theta}{30^\circ}+\frac{|\ln q_L|}{\ln 2},
\end{equation}
and greedily assign unique pairs in order of increasing $Q$, without replacement.

To ensure close correspondence in both skeleton geometry and the underlying DM structure, we further restrict the matched pairs to those satisfying $d_{\rm seg} \le 1000\,h^{-1}\,\mathrm{ckpc}$, $\Delta\theta \le 15^\circ$, and $0.75 \le q_L \le 4/3$ for the geometric segments. We additionally require the midpoint separation between their Diffuse DM mass axes to be no greater than $1000\,h^{-1}\,\mathrm{ckpc}$. This final criterion ensures that the surrounding DM backbones remain aligned even after matter bound to halos more massive than $10^{10}\,M_{\odot}$ is excluded. The resulting strictly matched sample contains $3235$, $3756$, and $3656$ segment pairs at $z=0$, 1, and 2, respectively.

\section{Filament Profiles and Width Measurements}
\label{sec:methods}

This section describes how we construct filament profiles, define characteristic widths, and compare profiles across segments of different widths. Readers primarily interested in the differences between Illustris and TNG can proceed directly to Section~\ref{sec:results}. Table~\ref{tab:filament-definitions} summarizes the sample selections and notation used throughout the results.

\begin{deluxetable*}{llcc}
\tabletypesize{\footnotesize}
\tablewidth{0pt}
\tablecaption{Samples, material selections, axes and radial measurements\label{tab:filament-definitions}}
\tablehead{\multicolumn{1}{l}{\textbf{Name or symbol}} & \multicolumn{1}{l}{\textbf{Meaning}} & \colhead{\textbf{Defined in}} & \colhead{\textbf{Used in}}}
\startdata
\multicolumn{4}{l}{\rule{0pt}{1.45em}\textbf{A. Segment and galaxy samples}} \\
\hspace*{0.8em}Full segment sample & \parbox[t]{0.46\textwidth}{\raggedright All selected segments in one run at one redshift.\strut} & \ref{sec:skeleton} & \ref{sec:width_tiers}, \ref{sec:proxy_results} \\
\hspace*{0.8em}Strictly matched sample & \parbox[t]{0.46\textwidth}{\raggedright One-to-one segment pairs satisfying the geometric and DM-axis matching criteria.\strut} & \ref{sec:matching} & \ref{sec:raw_profiles}, \ref{sec:metal_results} \\
\hspace*{0.8em}Width-tier sample & \parbox[t]{0.46\textwidth}{\raggedright Segments with valid DM mass-axis widths; both runs use the same tertile boundaries.\strut} & \ref{sec:width_method} & \ref{sec:width_tiers} \\
\hspace*{0.8em}Width-proxy sample & \parbox[t]{0.46\textwidth}{\raggedright Segments with a valid Raw DM segment-axis width and at least one tracer galaxy in the cylinder of radius $R_{\rm search}$ and length $L_{\rm seg}$ around the segment axis.\strut} & \ref{sec:proxy} & \ref{sec:proxy_results} \\
\hspace*{0.8em}Matched central galaxies & \parbox[t]{0.46\textwidth}{\raggedright Central galaxies paired across runs independently of filament matching.\strut} & \ref{sec:observables} & \ref{sec:hi_results} \\
\noalign{\vskip 3pt\hrule height 0.35pt\vskip 1pt}
\multicolumn{4}{l}{\rule{0pt}{1.45em}\textbf{B. Material selections}} \\
\hspace*{0.8em}Raw & \parbox[t]{0.46\textwidth}{\raggedright All material within the cylinder around the segment axis.\strut} & \ref{sec:masks} & \ref{sec:raw_profiles}, \ref{sec:width_tiers} \\
\hspace*{0.8em}Diffuse & \parbox[t]{0.46\textwidth}{\raggedright Material left after excluding gas cells and particles bound to FoF halos with $M_{\rm halo}>10^{10}\,M_\odot$.\strut} & \ref{sec:masks} & \ref{sec:raw_profiles}, \ref{sec:width_tiers} \\
\hspace*{0.8em}Subhalo-bound & \parbox[t]{0.46\textwidth}{\raggedright Gas assigned to a resolved \texttt{SUBFIND} subhalo.\strut} & \ref{sec:masks} & \ref{sec:hi_results}, \ref{sec:metal_results} \\
\hspace*{0.8em}Unbound & \parbox[t]{0.46\textwidth}{\raggedright Gas not assigned to any resolved \texttt{SUBFIND} subhalo.\strut} & \ref{sec:masks} & \ref{sec:hi_results}, \ref{sec:metal_results} \\
\noalign{\vskip 3pt\hrule height 0.35pt\vskip 1pt}
\multicolumn{4}{l}{\rule{0pt}{1.45em}\textbf{C. Axes, radii, and observables}} \\
\hspace*{0.8em}$\mathtt{AXIS}_{\mathtt{seg}}$ & \parbox[t]{0.46\textwidth}{\raggedright Straight line through the segment endpoints.\strut} & \ref{sec:masks} & \ref{sec:raw_profiles}, \ref{sec:proxy_results} \\
\hspace*{0.8em}$\mathtt{AXIS}_{\mathtt{mass}}$ & \parbox[t]{0.46\textwidth}{\raggedright Line parallel to the geometric segment axis through the transverse mass centroid of the chosen component.\strut} & \ref{sec:masks} & \ref{sec:raw_profiles}, \ref{sec:width_tiers} \\
\hspace*{0.8em}$L_{\rm seg}$ & \parbox[t]{0.46\textwidth}{\raggedright Distance between the endpoints of an individual segment.\strut} & \ref{sec:masks} & \ref{sec:raw_profiles}, \ref{sec:proxy_results} \\
\hspace*{0.8em}$R_{\rm search}$ & \parbox[t]{0.46\textwidth}{\raggedright Radius of the cylinder around the geometric segment axis ($2\,h^{-1}\,\mathrm{cMpc}$).\strut} & \ref{sec:masks} & \ref{sec:raw_profiles} \\
\hspace*{0.8em}$d_\perp$ & \parbox[t]{0.46\textwidth}{\raggedright Perpendicular distance between the component mass axis and the segment axis.\strut} & \ref{sec:masks} & \ref{sec:profiles_method} \\
\hspace*{0.8em}$r_{j,+}$ & \parbox[t]{0.46\textwidth}{\raggedright Outer radius of annulus $j$.\strut} & \ref{sec:profiles_method} & \ref{sec:raw_profiles} \\
\hspace*{0.8em}$R_{i,m}^{\rm mass}$ & \parbox[t]{0.46\textwidth}{\raggedright Radius from the mass axis of component $i$ at which its annular density first falls to the reference density, for material selection $m$.\strut} & \ref{sec:width_method} & \ref{sec:raw_profiles}, \ref{sec:width_tiers} \\
\hspace*{0.8em}$R_{i,m}^{\rm seg}$ & \parbox[t]{0.46\textwidth}{\raggedright Radius from the geometric segment axis at which the annular density of component $i$ first falls to the reference density, for material selection $m$.\strut} & \ref{sec:width_method} & \ref{sec:raw_profiles}, \ref{sec:proxy_results} \\
\hspace*{0.8em}$R_{\rm DM}$ & \parbox[t]{0.46\textwidth}{\raggedright Raw DM mass-axis width.\strut} & \ref{sec:width_method} & \ref{sec:width_tiers}, \ref{sec:metal_results} \\
\hspace*{0.8em}$x_i$ & \parbox[t]{0.46\textwidth}{\raggedright Distance from the component axis divided by the segment's DM mass-axis width for the same material selection.\strut} & \ref{sec:width_method} & \ref{sec:width_tiers}, \ref{sec:metal_results} \\
\hspace*{0.8em}$\langle Z_{\rm gas}\rangle_M$ & \parbox[t]{0.46\textwidth}{\raggedright Summed metal mass divided by summed gas mass at a given radius.\strut} & \ref{sec:profile_quantities} & \ref{sec:width_tiers}, \ref{sec:metal_results} \\
\hspace*{0.8em}$\rho_{\rm NEU}$ & \parbox[t]{0.46\textwidth}{\raggedright Neutral hydrogen density, including atomic and molecular hydrogen, measured as mass per unit annular volume.\strut} & \ref{sec:observables} & \ref{sec:hi_results} \\
\hspace*{0.8em}$f_{\rm NEU}$ & \parbox[t]{0.46\textwidth}{\raggedright Fraction of hydrogen mass that is neutral in an annulus.\strut} & \ref{sec:observables} & \ref{sec:hi_results} \\
\hspace*{0.8em}$F_{\rm NEU,sub}^{\rm high}$ & \parbox[t]{0.46\textwidth}{\raggedright Fraction of the neutral hydrogen mass in annuli with $f_{\rm NEU}\geq10^{-2}$ that is bound to resolved subhalos.\strut} & \ref{sec:observables} & \ref{sec:hi_results} \\
\hspace*{0.8em}$N_{\rm tr}$ & \parbox[t]{0.46\textwidth}{\raggedright Number of tracer galaxies within a cylinder of radius $R_{\rm search}$ and length $L_{\rm seg}$ centered on the geometric segment axis.\strut} & \ref{sec:proxy} & \ref{sec:proxy_results} \\
\hspace*{0.8em}$\eta_{\rm cyl}$ & \parbox[t]{0.46\textwidth}{\raggedright Tracer count divided by the count expected in the same cylinder at the simulation-wide mean tracer density.\strut} & \ref{sec:proxy} & \ref{sec:proxy_results} \\
\enddata
\tablecomments{In the width definitions, $i$ denotes DM or gas and $m$ denotes Raw or Diffuse. The reference density is the cosmic mean DM density $\bar\rho_{\rm DM}$ for DM and the cosmic mean baryon density $\bar\rho_{\rm b}$ for gas.}
\end{deluxetable*}

\subsection{Cylindrical shell profiles and radial coverage}
\label{sec:profiles_method}

We measure the DM, gas, and stellar density profiles about their respective mass axes. Temperature, pressure, metallicity, and neutral hydrogen quantities all use the gas mass axis. Galaxy counts are measured about the geometric segment axis, which can be located from the tracer galaxies alone.

For each segment we measure density in 60 concentric cylindrical shells, each $50\,\mathrm{ckpc}$ thick. The density in shell $j$ is calculated by dividing the enclosed mass between its inner and outer radii, $r_{j,-}$ and $r_{j,+}$, by the shell volume.

For each filament segment $s$, the density of component $i$ in a complete cylindrical annulus $j$ is calculated as
\begin{equation}
\rho_{i,j}^{(s)} = \frac{\sum_{k\in\mathcal{A}_{i,j}^{(s)}} m_k}{\pi (r_{j,+}^2-r_{j,-}^2)L_{\rm seg}^{(s)}}\,,
\label{eq:segment-shell-density}
\end{equation}
where the sum runs over all selected particles or cells of component $i$ within the annulus, and $L_{\rm seg}^{(s)}$ is the segment length. This calculation yields an individual density profile for each segment, which can then be compared across segments or combined for statistical analysis.

We initially extract simulation particles and cells within a cylinder centered on the geometric segment axis, $\mathtt{AXIS}_{\mathtt{seg}}$. However, the mass-weighted axis of a given component may be offset from this geometric axis, causing an outer shell centered on the mass-weighted axis to extend beyond the sampled region (Figure~\ref{fig:width-method}b). We therefore include a shell only if its entire volume lies within the extraction cylinder, satisfying
\begin{equation}
 d_\perp+r_{j,+}\leq R_{\rm search},
 \label{eq:fil19-annular-support}
\end{equation}
where $d_\perp$ is the perpendicular distance between the two axes; it is zero when the profile is centered on the geometric segment axis. Our choice of $R_{\rm search} = 2\,h^{-1}\,\mathrm{cMpc}$ balances radial completeness against environmental contamination: a smaller search radius would truncate wider filaments before their radial density profiles reach the cosmic mean, whereas a much larger search radius would increasingly incorporate contamination from neighboring or intersecting filaments (see Appendix~\ref{app:centering_support} for a quantitative test).

Figure~\ref{fig:matched-segment-example} illustrates this local measurement geometry for a representative matched segment pair at $z=0$, showing the projected gas overdensity together with $\mathtt{AXIS}_{\mathtt{seg}}$, the gas $\mathtt{AXIS}_{\mathtt{mass}}$, and the three-dimensional gas filament width $\pm R_{\rm gas}^{\rm mass}$. Even for this single matched pair, the diffuse gas and embedded halo gas in TNG are visibly more concentrated toward the filament spine, whereas the gas distribution in Illustris appears more spatially extended.

\subsection{Segment widths and rescaled profiles}
\label{sec:width_method}

We normalize the DM and gas density profiles by their respective cosmic means, $\bar\rho_{\rm DM}$ and $\bar\rho_{\rm b}$. For each segment and component $i\in{\mathrm{DM,gas}}$, we define the characteristic width as the radius where $\rho_i(r)/\bar\rho_i$ first falls below unity moving outward from the axis (Figure~\ref{fig:width-method}c). We identify the first pair of adjacent complete annuli that bracket this threshold and linearly interpolate $\log_{10}[\rho_i(r)/\bar\rho_i]$ as a function of $r$ to determine the crossing radius. We denote the resulting width for material selection $m\in{\mathrm{raw,diffuse}}$ by $R_{i,m}^{\rm mass}$ or $R_{i,m}^{\rm seg}$, depending on whether the profile is measured around $\mathtt{AXIS}_{\mathtt{mass}}$ or $\mathtt{AXIS}_{\mathtt{seg}}$, respectively. For brevity, we refer to the fiducial Raw DM mass-axis width simply as $R_{\rm DM}$ when the context is clear.

A segment is considered to have a \emph{valid width} for component $i$ if its density profile crosses below the cosmic mean within the available range of complete annuli. Segments whose density remains above the cosmic mean throughout this range are not assigned a width for that component, typically indicating a particularly broad segment. The absence of a valid width does not invalidate the inner profile: two matched segments can still be compared at any radius where both have a complete annulus, even if one does not reach the cosmic mean within the sampled region.

Previous studies have shown that filaments of different widths exhibit distinct cross-sectional density profiles, but that their DM and gas profiles become approximately self-similar when radii are normalized by each filament's characteristic width (e.g., \citealt{ZhuZhangFeng2021,YangEtAl2025,XuEtAl2026}). To further test this self-similarity, we divide the segments into three DM-width groups (Narrow, Middle, and Wide) and compare their profiles after rescaling the radius by each segment's own DM width. At each redshift, we rank all segments with valid DM mass-axis widths from Illustris and TNG jointly, regardless of whether they have a matched counterpart, and divide the combined sample into three equal-sized groups. We determine the width boundaries separately for the Raw and Diffuse selections, using the corresponding DM widths in each case.

In practice, we construct the rescaled profiles by transforming the radial coordinate of each segment's measured profile. Specifically, for component $i$ in segment $s$, we divide the annular radius measured from its mass axis by the corresponding DM mass-axis width:
\begin{equation}
x_i^{(s)}=\frac{r_i^{(s)}}{R_{\rm DM,m}^{\rm mass,(s)}}\,.
\label{eq:segment-scaled-radius}
\end{equation}
For example, consider two segments with DM widths of 800 and 1600 ckpc. At a rescaled radius of $x=0.5$, their gas density profiles are evaluated 400 and 800 ckpc from their respective gas mass axes. Thus, the comparison uses the same fraction of each segment's DM width, without moving or recounting any gas cells.

At each rescaled radius, we calculate the median gas density across all segments with measurements reaching that radius, interpolating between adjacent radial bins where necessary. We repeat this procedure at all radii for each width group and simulation. Because fewer segments contribute at larger radii, we show a median profile only where at least 30 segments and at least 25\% of the group contribute. Thus, for a group of 200 segments, at least 50 must contribute at a given radius.

\subsection{Gas and stellar profile quantities}
\label{sec:profile_quantities}

We normalize stellar mass density by the cosmic mean baryon density $\bar\rho_{\rm b}$, placing gas and stars on a common baryonic scale. Stellar profiles and centroids use only particles with positive stellar formation times, excluding temporary wind particles. For each material selection, the stellar mass and mass axis are computed from the same retained particles; the Diffuse selection additionally applies the FoF mask defined in Section~\ref{sec:masks}. A complete annulus containing no stars contributes zero density. If the source cylinder contains no positive stellar mass, we measure its zero-density profile about the geometric segment axis, but its physical stellar centroid remains undefined and is excluded from offset statistics.

Within each annulus, we calculate the gas-mass-weighted temperature $T_{\rm gas}$ and volume-weighted thermal pressure $P_{\rm th}$. The unscaled matched profiles show the median and 16th--84th percentiles across the same contributing pairs in the two simulations at each radius. Complete, finite, positive values are required for DM density, gas density, temperature, and pressure; stellar density may also be zero. For each segment annulus, $Z_{\rm gas}=M_Z/M_{\rm gas}$ is the gas-mass-weighted metal mass fraction. In the unscaled matched profiles, we take its median and 16th--84th percentiles across segments with complete annuli, finite gas and metal masses, positive gas mass, and $0\leq M_Z\leq M_{\rm gas}$ in both simulations, retaining true zero metallicities. Each contributing segment has equal weight. For filaments in a width group, we instead interpolate metal mass and gas mass separately onto the common scaled radial grid, sum each over contributing segments, and calculate $\langle Z_{\rm gas}\rangle_M=\sum M_Z/\sum M_{\rm gas}$. This mass-weighted mean, also used in the gas-composition analysis, can differ from the median of individual segment metallicities.

\subsection{Neutral hydrogen profiles}
\label{sec:observables}

We calculate the neutral hydrogen density in each complete annulus as $\rho_{\rm NEU}=M_{\rm NEU}/V_j$, where $M_{\rm NEU}$ includes both atomic and molecular hydrogen \citep{Diemer2018}. As in Figure~\ref{fig:filament-overview}, we adopt a common reference density for both simulations and all redshifts, $\rho_{\rm NEU,ref}=0.2371\,M_\odot\,\mathrm{ckpc}^{-3}$, given by the arithmetic mean of their simulation volume-wide neutral hydrogen densities at $z=0$. To identify the gas associated with the neutral component, we select annuli with neutral fractions $f_{\rm NEU}=M_{\rm NEU}/M_{\rm H}\geq10^{-2}$, where $M_{\rm H}=0.76\,M_{\rm gas}$, and measure the fraction of their neutral mass bound to resolved subhalos, denoted by $F_{\rm NEU,sub}^{\rm high}$. For comparisons of neutral hydrogen mass per unit filament length, we divide each segment's enclosed neutral hydrogen mass by its length, $L_{\rm seg}$, before averaging across segments.

To test whether corresponding galaxies retain different amounts of neutral hydrogen in the two simulations, we match central galaxies using the official Lagrangian subhalo cross-match \citep{LovellEtAl2018}, requiring $M_\star\geq10^9\,M_\odot$ in both runs. We then compare their neutral hydrogen masses in bins of host halo mass, assigning each pair the geometric mean of the $M_{200c}$ values of its two parent halos.

\subsection{Galaxy-count-based filament width estimator}
\label{sec:proxy}

Estimating filament widths observationally remains challenging. We therefore test whether the tracer-galaxy number density around a segment axis can predict $R_{\rm DM,raw}^{\rm seg}$. For each segment, we count tracer galaxies ($M_\star>10^9\,M_\odot$) within a cylinder centered on $\mathtt{AXIS}_{\mathtt{seg}}$, with fixed radius $R_{\rm search}=2\,h^{-1}\,\mathrm{cMpc}$ and length $L_{\rm seg}$. We normalize this count, $N_{\rm tr}$, by the expected count at the simulation-wide mean tracer density, $\bar n_{\rm tr}$, to obtain
\begin{equation}
 \eta_{\rm cyl}=
 \frac{N_{\rm tr}}{\bar n_{\rm tr}\,\pi R_{\rm search}^2 L_{\rm seg}}.
 \label{eq:fil19-count-enhancement}
\end{equation}
Thus, $\eta_{\rm cyl}=2$ indicates that the cylinder contains twice the number of tracer galaxies expected at the mean density. Calculating $\eta_{\rm cyl}$ requires only galaxy counts; DM widths are used to calibrate its relation to $R_{\rm DM,raw}^{\rm seg}$.

To calibrate $\eta_{\rm cyl}$ as an observational proxy for the DM filament width, we select segments from the full sample with $N_{\rm tr}>0$ and a valid Raw DM segment-axis width, $R_{\rm DM,raw}^{\rm seg}$, which constitute the width-proxy segment sample. At each redshift, we fit the power-law relation
\begin{equation}
 \log_{10}\!\left(R_{\rm DM,raw}^{\rm seg}/\mathrm{ckpc}\right)
 = A_z+B_z\log_{10}\eta_{\rm cyl}
 \label{eq:fil19-width-proxy}
\end{equation}
using Huber regression to reduce the influence of large residuals \citep{Huber1964}. We assign the two simulations equal total weight so that neither dominates the fit due to its larger sample size. For the scatter $\sigma_{\rm rob}$, we take the median absolute deviation (MAD) of the log-width residuals from their median and scale it to match the standard deviation of a Gaussian distribution.

\section{Results}
\label{sec:results}

\subsection{Radial density profiles, gas properties, and filament widths}
\label{sec:raw_profiles}
\label{sec:hi_results}

\begin{figure*}[!tp]
\centering
\includegraphics[width=\textwidth,height=.76\textheight,keepaspectratio]{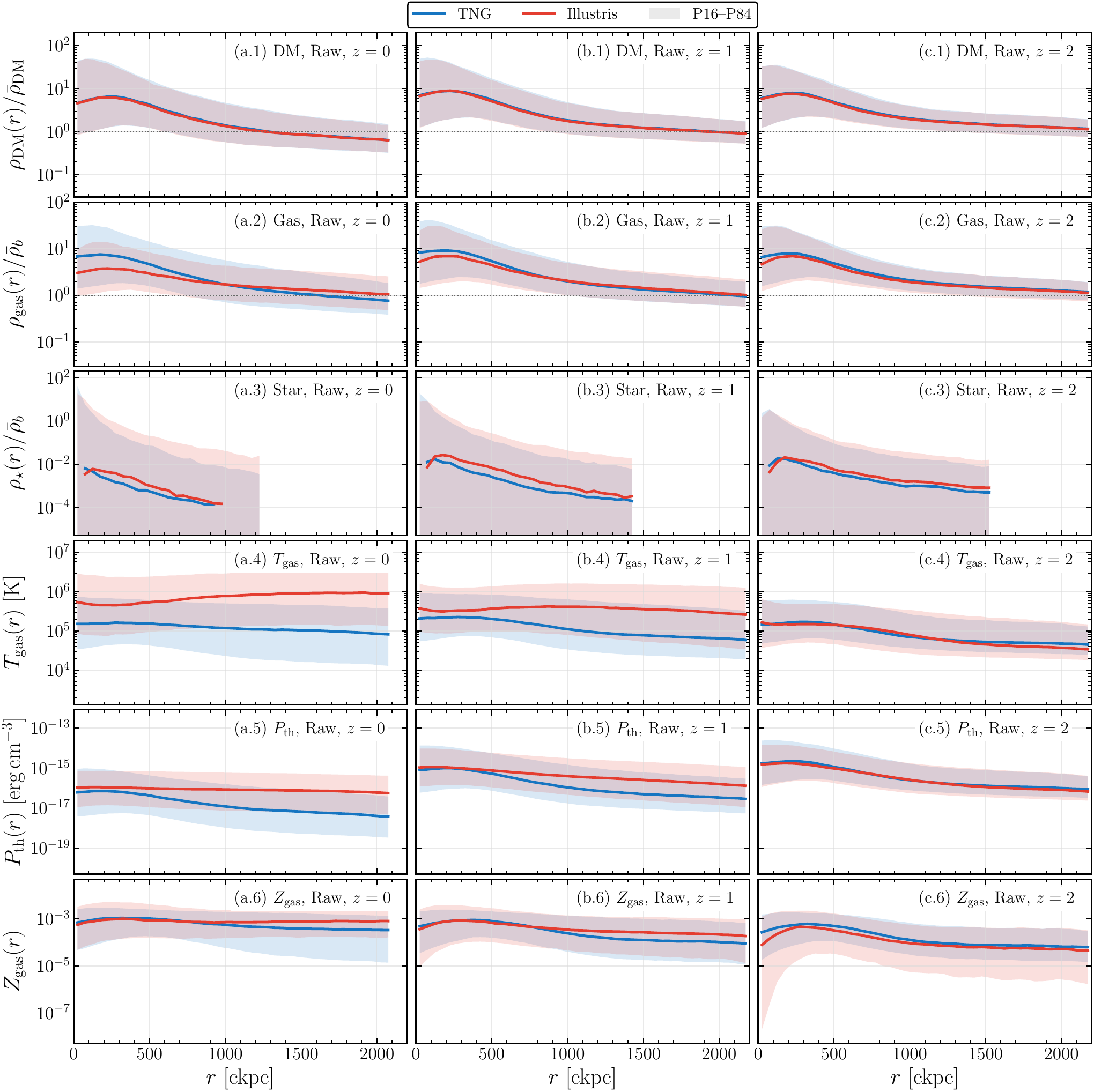}
\caption{Filament Raw radial profiles for strictly matched filament segments at $z=0$, 1, and 2 (left to right). The six rows show DM density normalized by $\bar\rho_{\rm DM}$, gas and genuine-star densities normalized by $\bar\rho_{\rm b}$, gas-mass-weighted temperature, volume-weighted thermal pressure, and gas metallicity $Z_{\rm gas}=M_Z/M_{\rm gas}$. Radius is measured from the corresponding Raw component mass axis; all gas quantities use the gas axis. Solid blue (TNG) and red (Illustris) curves show segment medians, with shaded 16th--84th percentile ranges.  True zero stellar densities and metallicities enter the statistics; zero quantiles cannot be drawn on logarithmic axes, and shading extending to zero is clipped at the lower axis limit. Horizontal dotted lines mark unity in the DM and gas rows.}
\label{fig:raw-compact-profiles}
\end{figure*}

Figure~\ref{fig:raw-compact-profiles} compares the Raw DM, gas, and stellar density profiles together with gas temperature, thermal pressure, and metallicity. Each quantity is evaluated over the common subset of strictly matched pairs with complete and valid annuli in both simulations at that radius (Section~\ref{sec:profile_quantities}). Neither member needs a measured width. Curves are shown only at $r\leq2200\,\mathrm{ckpc}$ where at least 80\% of the matched sample contributes. The top row of Figure~\ref{fig:raw-compact-profiles} demonstrates that across all three redshifts, the median DM density profiles $\rho_{\rm DM}(r)/\bar\rho_{\rm DM}$ are nearly indistinguishable between the two simulations, declining from central densities of $\sim5$--$9$ times the cosmic mean to unity near $r\sim1000\,\mathrm{ckpc}$, with similar 16th--84th percentile ranges.

In contrast, the second row of Figure~\ref{fig:raw-compact-profiles} indicates that the baryonic profiles diverge progressively toward lower redshift. The median gas density profiles, $\rho_{\rm gas}(r)/\bar\rho_{\rm b}$ , agree closely at $z=2$ but differ substantially by $z=0$. TNG retains roughly twice the gas density in the filament interiors, reaching $\sim 7$ times the cosmic mean baryon density compared with $\sim 3.5$ times in Illustris at $r\lesssim300\,\mathrm{ckpc}$. Conversely, Illustris exhibits slightly higher gas densities in the outskirts ($r\gtrsim800\,\mathrm{ckpc}$), consistent with more efficient outward redistribution of gas by stronger feedback.

The third row shows the density profiles of genuine star particles. At intermediate radii, Illustris generally has higher median stellar densities than TNG, with Illustris-to-TNG ratios of 2.66, 2.20, and 1.30 at $r=275\,\mathrm{ckpc}$ for $z=0$, 1, and 2, respectively. This trend reverses toward the innermost regions. In both simulations, the median stellar density is zero in the innermost annulus ($0$--$50\,\mathrm{ckpc}$, centered at $25\,\mathrm{ckpc}$), while the 16th percentile remains zero throughout the displayed radial range. This low central median primarily reflects offsets between individual galaxies and the segment's stellar mass centroid, rather than an intrinsic lack of stars near the galaxies. The stellar profiles reach smaller outer radii than the gas profiles partly because larger offsets of the stellar mass axes reduce the number of complete annuli.

The fourth and fifth rows of Figure~\ref{fig:raw-compact-profiles} show that the gas thermodynamic differences between the two simulations are even more pronounced. At $z=2$, the median gas temperature ($T_{\rm gas}\sim1$--$2\times10^5\,\mathrm{K}$ in the core, declining to $\sim4\times10^4\,\mathrm{K}$ toward the outskirts) and thermal pressure ($P_{\rm th}\sim10^{-16}$--$10^{-15}\,\mathrm{erg\,cm^{-3}}$) are similar in both simulations. By $z=1$, and especially $z=0$, Illustris filaments become substantially hotter and more pressurized across the measured radial range (out to $\sim2\,\mathrm{cMpc}$). At $z=0$, the median temperature in Illustris remains at $\sim5\times10^5$--$10^6\,\mathrm{K}$ from the spine to the outskirts, compared with $\sim1$--$1.6\times10^5\,\mathrm{K}$ in TNG. Consequently, despite its lower inner gas density, Illustris has thermal pressures approximately 3--10 times higher in the filament outskirts.

The bottom row of Figure~\ref{fig:raw-compact-profiles} shows moderate metallicity differences that vary with radius and redshift. At $z=0$ and 1, TNG filaments generally have higher metallicities in the inner regions, whereas Illustris becomes more enriched beyond $\sim0.75\,\mathrm{cMpc}$. At $r=2025\,\mathrm{ckpc}$, the Illustris-to-TNG metallicity ratios are 2.42 and 2.09, respectively. At $z=2$, TNG filaments are more enriched across the entire radial range. These comparisons are between segment medians; the shaded bands represent the broad segment-to-segment scatter, not confidence intervals on the differences.

\begin{figure*}[!tp]
\centering
\includegraphics[width=\textwidth,height=.72\textheight,keepaspectratio]{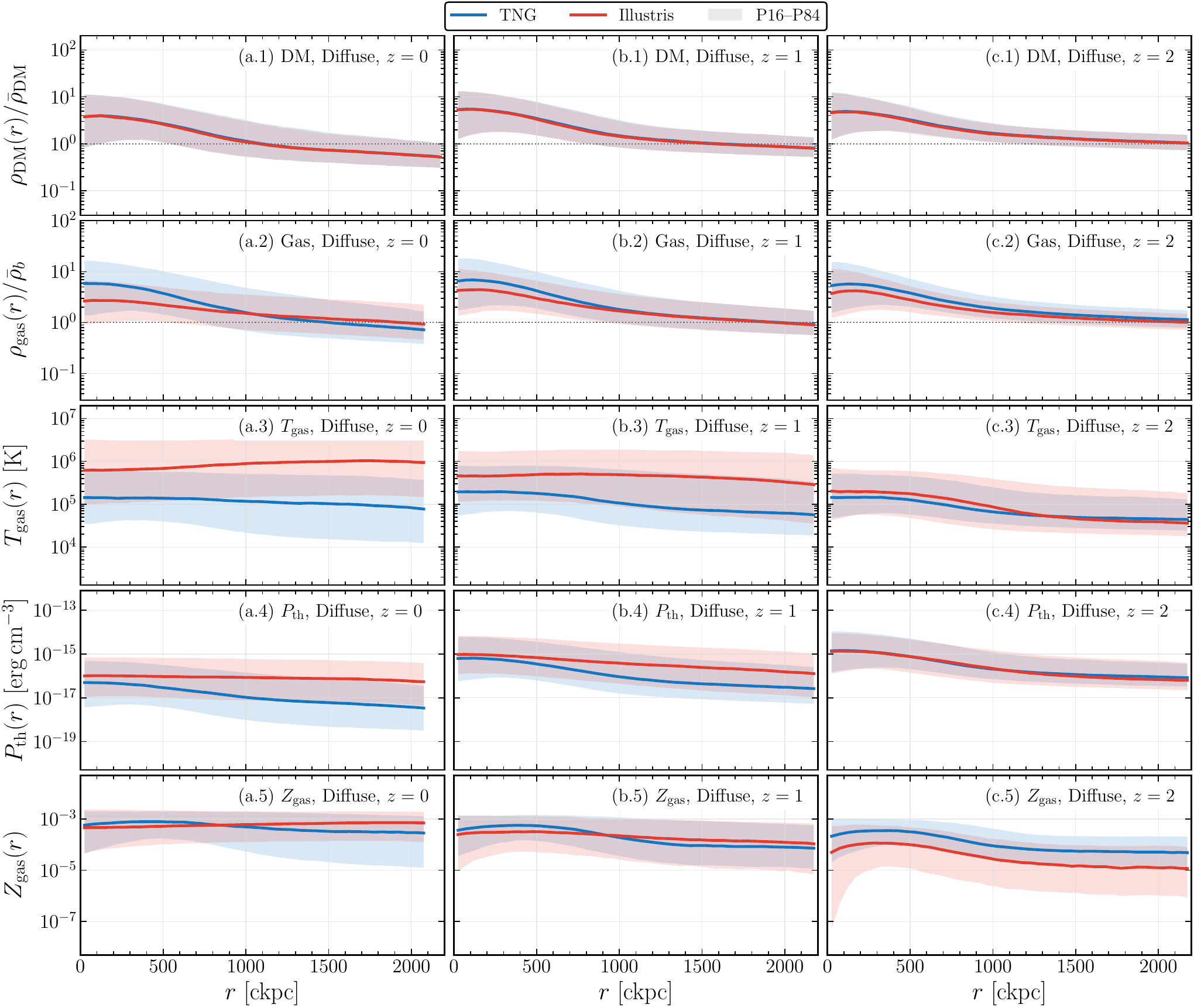}
\caption{Filament diffuse radial profiles for strictly matched filament segments, with material bound to FoF halos with $M_{\rm halo}>10^{10}\,M_\odot$ excluded. Columns show $z=0$, 1, and 2; the five rows show normalized DM density, normalized gas density, gas-mass-weighted temperature, volume-weighted thermal pressure, and segment gas metallicity. Radius is measured from the relevant Diffuse component mass axis. Blue and red solid curves are TNG and Illustris medians, with shaded 16th--84th percentile ranges. Normalizations follow Figure~\ref{fig:raw-compact-profiles}. At each radius, we use only matched pairs with valid annuli in both simulations and retain radii supported by at least 80\% of the matched sample. True zero metallicities are retained; this figure has no stellar-density row.}
\label{fig:diffuse-compact-profiles}
\end{figure*}

A natural question is whether these low-redshift baryonic differences arise primarily from gas within massive halos embedded in the filament cylinders or persist in the surrounding diffuse gas. Figure~\ref{fig:diffuse-compact-profiles} repeats the paired profile comparison for the Diffuse selection, excluding all material bound to FoF halos with $M_{\rm halo}>10^{10}\,M_\odot$ while retaining unbound matter and smaller halos. This masking reduces the central DM and gas densities from $\sim5$--$9$ to $\sim3$--$6$ times their respective cosmic means. Nevertheless, the close agreement in DM profiles and the major baryonic differences persist: TNG retains higher inner gas densities, whereas Illustris exhibits substantially higher gas temperatures and thermal pressures at $z=0$ and 1. Thus, the low-redshift thermodynamic divergence extends beyond gas bound to massive halos and is also present in the diffuse gas along the filament spines and outskirts.

The metallicity profiles of diffuse gas in filaments retain the radial reversal at low redshift: TNG is generally more enriched near the axis, whereas Illustris is more enriched beyond $\sim0.85$--$0.90\,\mathrm{cMpc}$. At $r=2025\,\mathrm{ckpc}$, the Illustris-to-TNG median ratios are 2.42 at $z=0$ and 1.53 at $z=1$. At $z=2$, TNG has 3.0--4.4 times higher median metallicity across the displayed range. Thus, the redshift-dependent metallicity contrast persists in the gas outside massive halos.

\begin{figure*}[!tp]
\centering
\includegraphics[width=\textwidth,height=.69\textheight,keepaspectratio]{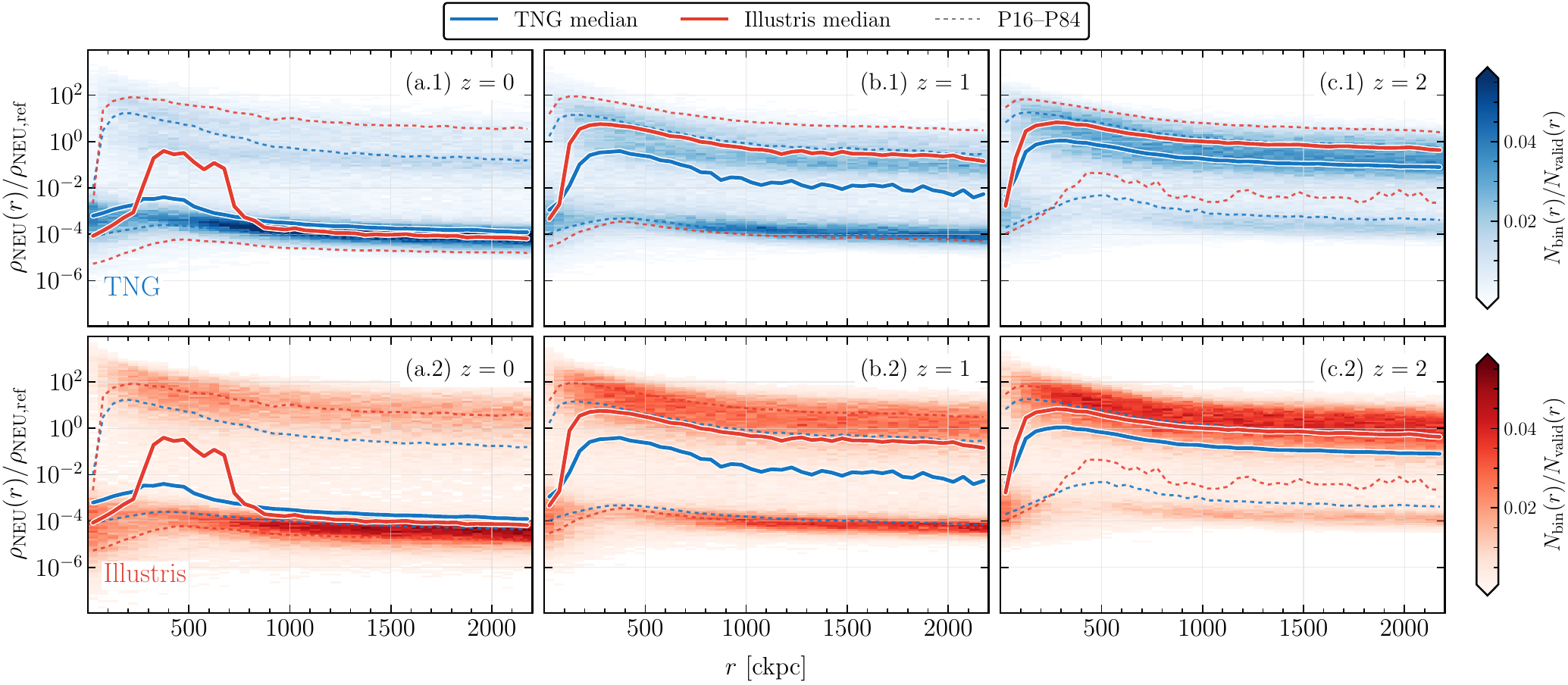}
\caption{Total neutral hydrogen density around strictly matched filament segments at $z=0$, 1, and 2 (left to right). Radius, r, is the comoving distance from the Raw gas mass axis. All panels use the same reference density, the arithmetic mean of the two simulation-wide neutral hydrogen densities at $z=0$. At each radius the color gives the fraction of complete annuli in each logarithmic density bin, $N_{\rm bin}(r)/N_{\rm valid}(r)$, for TNG (blue, top) or Illustris (red, bottom). Both rows show the TNG and Illustris medians as solid blue and red lines, respectively; thin dashed lines mark the 16th and 84th percentiles.}
\label{fig:neutral-high-branch}
\end{figure*}

With upcoming facilities such as the SKA, the neutral hydrogen distribution in cosmic filaments will become increasingly accessible to observation. We therefore examine the neutral component before turning to characteristic filament widths. Figure~\ref{fig:neutral-high-branch} shows the neutral hydrogen density profiles measured around the gas mass axis. At $z=0$, high-density annuli are more prominent in Illustris at $r\simeq300$--$700\,\mathrm{ckpc}$, where its median density also exceeds that in TNG. Within $1000\,\mathrm{ckpc}$, Illustris contains 3.6 times more neutral hydrogen per unit filament length than TNG, despite having nearly half as much total hydrogen.

To identify where the neutral gas resides, we select annuli by neutral fraction ($f_{\rm NEU}\geq10^{-2}$), rather than by the density shown in Figure~\ref{fig:neutral-high-branch}. Resolved subhalos contain $93.3\%$--$99.8\%$ of the neutral mass in these annuli across both simulations and all three redshifts. At $z=0$, although the numbers of nearby gas-bearing subhalos are similar, the neutral mass per contributing host is $1.9$--$3.2$ times higher in Illustris. This difference is also evident across the full simulation volume: at all three redshifts, matched central galaxies in halos below $\sim10^{12}\,M_\odot$ retain more neutral hydrogen in Illustris than in TNG, consistent with the previously reported excess of neutral hydrogen in Illustris subhalos \citep{DiemerEtAl2019}. At fixed halo mass, the contrast is similar for galaxies near and away from the matched filaments.

\begin{figure*}[!tp]
\centering
\includegraphics[width=\textwidth,height=.69\textheight,keepaspectratio]{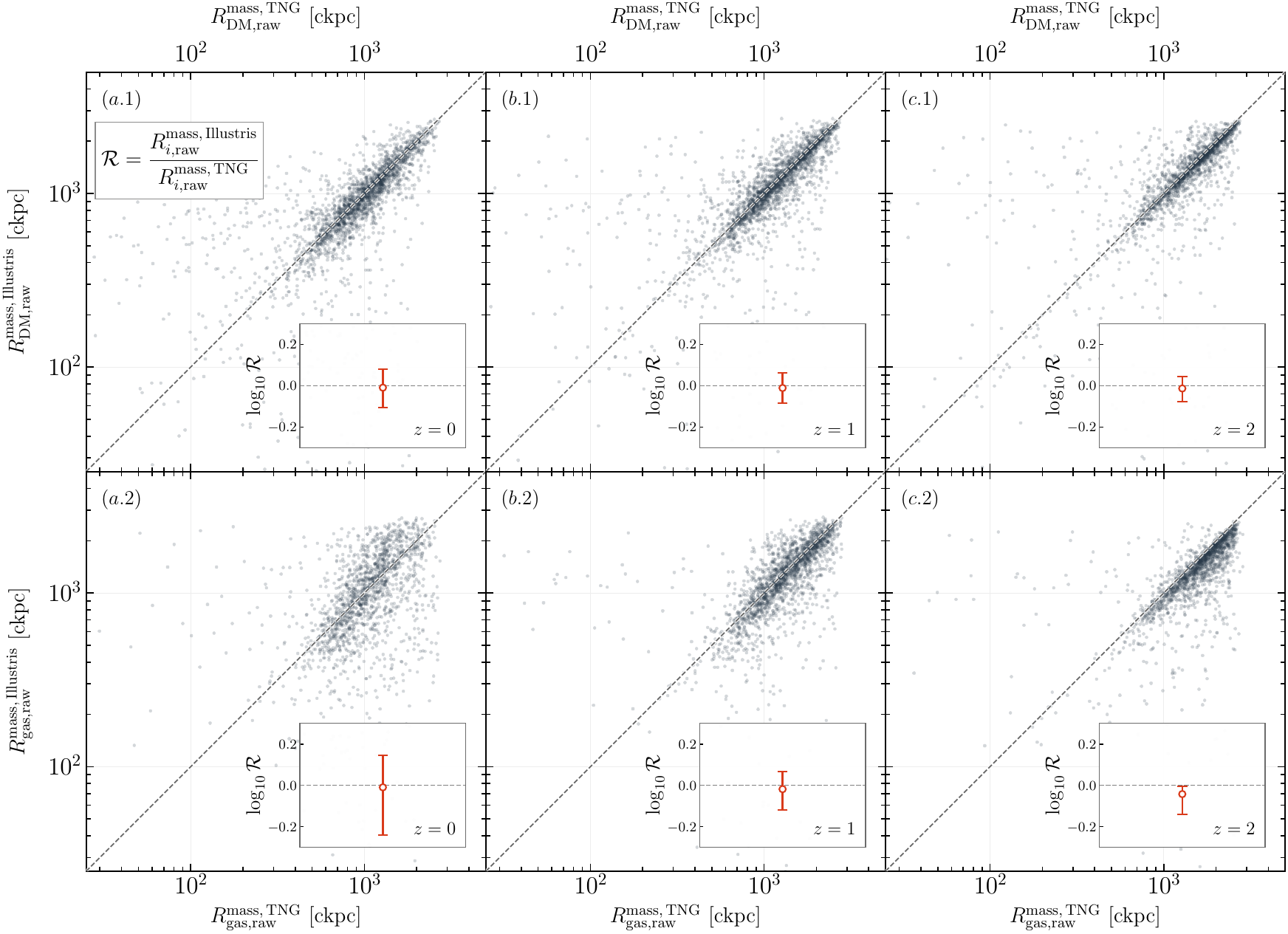}
\caption{One-to-one comparison of Raw mass-axis filament widths $R_{i,{\rm raw}}^{\rm mass}$ for strictly matched segment pairs in Illustris (vertical axis) versus TNG (horizontal axis). Panels (a.1)--(c.1) show DM widths ($i=\mathrm{DM}$) and Panels (a.2)--(c.2) show gas widths ($i=\mathrm{gas}$) at $z=0, 1,$ and $2$, respectively, with diagonal dashed lines indicating equal widths. The inset in each panel displays the median (circle) and 16th--84th percentile interval (error bar) of the per-pair logarithmic width ratio $\log_{10}\mathcal{R}$, where $\mathcal{R} \equiv R_{i,{\rm raw}}^{\rm mass,Illustris}/R_{i,{\rm raw}}^{\rm mass,TNG}$. At $z=0, 1,$ and $2$, the comparison includes $2519$, $2558$, and $2021$ matched pairs with valid DM widths in both simulations, and $1623$, $2050$, and $1714$ matched pairs with valid gas widths.}
\label{fig:paired-raw-widths}
\end{figure*}

Given the close agreement between the median DM profiles in Illustris and TNG, we next ask whether the characteristic widths of individual matched segments also agree. Figure~\ref{fig:paired-raw-widths} compares the paired Raw mass-axis widths, $R_{i,{\rm raw}}^{\rm mass}$, for DM (top row) and gas (bottom row), including only pairs with valid measurements for the component shown. For DM, the median logarithmic width ratios, $\log_{10}\mathcal{R}$, where $\mathcal{R}\equiv R_{i,{\rm raw}}^{\rm mass,Illustris}/R_{i,{\rm raw}}^{\rm mass,TNG}$, are $-0.009$, $-0.011$, and $-0.013\,\mathrm{dex}$ at $z=0$, 1, and 2, respectively. The 16th--84th percentile intervals narrow from $[-0.106,+0.080]\,\mathrm{dex}$ at $z=0$ to $[-0.077,+0.044]\,\mathrm{dex}$ at $z=2$, corresponding to half-widths of $0.06$--$0.09\,\mathrm{dex}$. Gas widths show similarly small median offsets ($-0.010$, $-0.019$, and $-0.042\,\mathrm{dex}$), but substantially larger pair-to-pair scatter at all three redshifts, reaching $[-0.240,+0.145]\,\mathrm{dex}$ at $z=0$.

Excluding halos with $M_{\rm halo}>10^{10}\,M_\odot$ has little effect on median filament widths. The median logarithmic change from Raw to Diffuse is less than $0.002\,\mathrm{dex}$ when measured about the fixed geometric segment axis, $\mathtt{AXIS}_{\mathtt{seg}}$, and approximately $0.01\,\mathrm{dex}$ about the recomputed component mass axis, $\mathtt{AXIS}_{\mathtt{mass}}$. Thus, the characteristic DM width is nearly unchanged by removing matter bound to halos, although individual matched pairs exhibit some scatter.

\subsection{Profiles rescaled by the DM width}
\label{sec:width_tiers}

\begin{figure*}[!tp]
\centering
\includegraphics[width=\textwidth,height=.69\textheight,keepaspectratio]{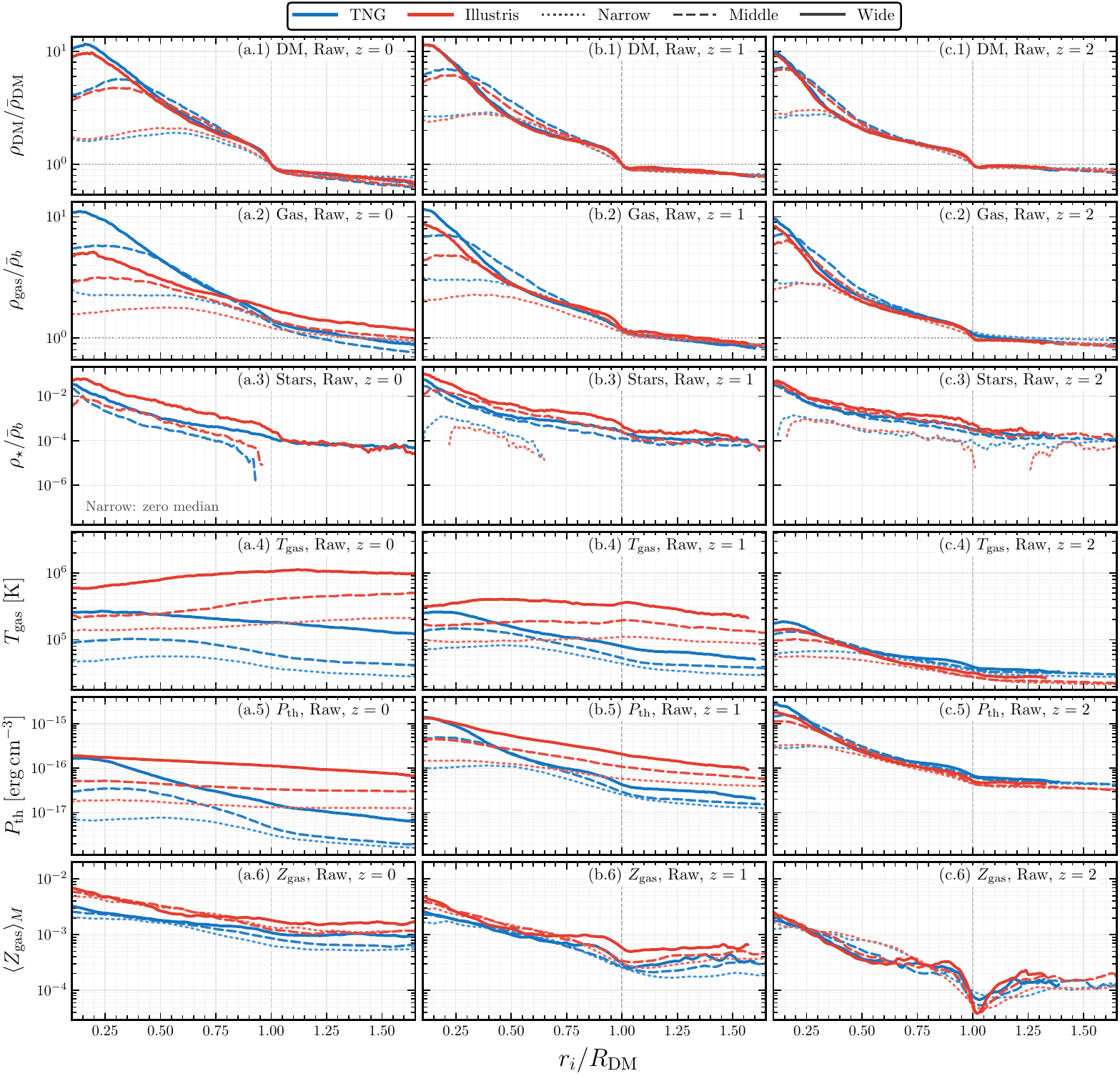}
\caption{Radial profiles of filament properties rescaled by each segment's DM mass-axis width, $R_{\rm DM} \equiv R_{\rm DM,raw}^{\rm mass}$, for segments with a valid Raw DM width in each full segment sample, without a matching requirement, at $z=0$ (left column), $z=1$ (middle column), and $z=2$ (right column). From top to bottom, Panels (a.1)--(c.1) show normalized DM density $\rho_{\rm DM}/\bar\rho_{\rm DM}$, Panels (a.2)--(c.2) show normalized gas density $\rho_{\rm gas}/\bar\rho_{\rm b}$, Panels (a.3)--(c.3) show normalized stellar density $\rho_\star/\bar\rho_{\rm b}$, with wind particles excluded, fourth and fifth rows show the median gas temperature and thermal pressure, respectively, and the sixth row shows the mass-weighted gas metallicity $\langle Z_{\rm gas}\rangle_M$ (metal mass fraction). Transverse radius $r_i$ is measured from the corresponding component mass axis $\mathtt{AXIS}_{\mathtt{mass}}$. Blue and red curves denote TNG and Illustris, while dotted, dashed, and solid line styles represent the Narrow, Middle, and Wide width groups defined in Section~\ref{sec:width_method}. Vertical dashed lines mark $r_i/R_{\rm DM} = 1$, and horizontal dotted lines in the top two rows mark the cosmic mean density of unity.  In Panel (a.3), both simulations have zero Narrow-group median stellar density at every supported radius; in Panel (b.3), these medians vanish at outer radii. True zero densities enter the medians, while zero medians are omitted from the logarithmic curves.}
\label{fig:raw-width-tiers}
\end{figure*}

Previous studies have shown that DM and gas density profiles vary systematically with filament width but become approximately self-similar when radii are normalized by each filament's characteristic width (\citealt{ZhuZhangFeng2021,YangEtAl2025,XuEtAl2026}). We therefore test whether filaments with similar $R_{\rm DM}$ exhibit consistent cross-simulation trends in their DM and gas properties. Figure~\ref{fig:raw-width-tiers} compares rescaled profiles for three Raw width groups, comprising all segments with a valid Raw DM mass-axis width, $R_{\rm DM}\equiv R_{\rm DM,raw}^{\rm mass}$, regardless of whether they have a matched counterpart. The boundaries between the Narrow, Middle, and Wide groups are $(695.45,1122.51)$, $(877.44,1373.65)$, and $(1116.82,1690.17)\,\mathrm{ckpc}$ at $z=0$, 1, and 2, respectively. For each component, the radius is measured from its own mass axis and normalized by the segment's $R_{\rm DM}$.

Both DM and gas densities rise sharply toward $r/R_{\rm DM}\lesssim1$, before increasing at different rates toward the filament center. This central concentration reflects the rapid gravitational collapse that forms filaments and supports $R_{\rm DM}$ as a physically motivated measure of filament width. Although the inner profiles ($r/R_{\rm DM}\lesssim0.5$) remain stratified by width, with wider filaments having higher central densities, the three groups converge toward a common outer DM profile near and beyond $r/R_{\rm DM}\approx1$ at all three redshifts in both simulations. The rescaled gas density profiles (panels a.2--c.2) show similar convergence in the outer regions, despite being measured around the gas mass axis and normalized by the DM width. As shown in Appendix~\ref{app:diffuse_tiers}, diffuse-matter profiles exhibit similar self-similarity, particularly in the outer DM profiles at all three redshifts and in the outer gas profiles at $z=1$ and 2. Overall, these results demonstrate the approximate self-similarity of the rescaled density profiles, consistent with previous studies (\citealt{ZhuZhangFeng2021,YangEtAl2025,XuEtAl2026}).

At fixed $R_{\rm DM}$, the rescaled DM density profiles remain similar between the simulations, although Illustris has slightly lower densities at $r/R_{\rm DM}<0.75$, possibly reflecting its stronger baryonic feedback. In contrast, the gas density, temperature, metallicity, and thermal pressure profiles show substantial cross-simulation differences. Illustris generally has lower gas densities at $r/R_{\rm DM}\lesssim1$ but higher densities farther out, as well as hotter gas, particularly in the outskirts. The stellar profiles in the third row of Figure~\ref{fig:raw-width-tiers} use the same genuine-star selection as Figure~\ref{fig:raw-compact-profiles}, but summarize fixed full-sample width groups rather than strictly matched pairs. At $z=0$ and 1, wider filaments tend to contain hotter gas at higher thermal pressures in both simulations, consistent with previous findings \citep{ZhuZhangFeng2021,YangEtAl2025}. Nevertheless, Illustris remains hotter than TNG at fixed DM width. The same cross-simulation trends persist in the halo-excluded rescaled profiles (Appendix~\ref{app:diffuse_tiers}).

The bottom row of Figure~\ref{fig:raw-width-tiers} shows the mass-weighted mean gas metallicity, $\langle Z_{\rm gas}\rangle_M$, for each width group. Unlike the segment medians in Figures~\ref{fig:raw-compact-profiles} and \ref{fig:diffuse-compact-profiles}, this statistic gives greater weight to gas-rich segments at each scaled radius. At $z=0$, Illustris is more enriched across most of the measured range in all three Raw width groups. At $z=1$, the profiles are more similar, with the clearest difference in the outskirts of Wide filaments. Excluding halos with $M_{\rm halo}>10^{10}\,M_\odot$ changes this comparison: at $z=0$ and 1, the Diffuse profiles cross or converge at some radii, although Illustris remains more enriched in the outer regions of Wide filaments (Appendix~\ref{app:diffuse_tiers}). At $z=2$, the outer Diffuse gas is less enriched in Illustris. Both simulations also show a pronounced metallicity dip near $r_{\rm gas}/R_{\rm DM}=1$ in the Raw profiles, which is much weaker in the Diffuse profiles. We examine the gas components responsible for this dip in Section~\ref{sec:metal_results}.

\subsection{A galaxy-count estimator of the DM width}
\label{sec:proxy_results}

The paired-width comparison in Section~\ref{sec:raw_profiles} shows that matched filaments have closely agreeing Raw DM mass-axis widths, $R_{\rm DM}$. We now test whether galaxy counts alone can predict the Raw DM width about the geometric segment axis, $R_{\rm DM}^{\rm seg}\equiv R_{\rm DM,raw}^{\rm seg}$, which differs mildly from the mass-axis width used to rescale the profiles. As shown in Appendix~\ref{app:tracer_counts}, the cumulative tracer-galaxy count enhancements around strictly matched segments also agree closely between Illustris and TNG. Within $R_{\rm search}=2\,h^{-1}\,\mathrm{cMpc}$, the median enhancements for TNG and Illustris are 2.05 and 2.03 at $z=0$, 2.50 and 2.52 at $z=1$, and 3.24 and 3.10 at $z=2$. This consistency motivates calibrating the width estimator using the combined samples.

\begin{figure*}[!htp]
\centering
\includegraphics[width=\textwidth,height=.69\textheight,keepaspectratio]{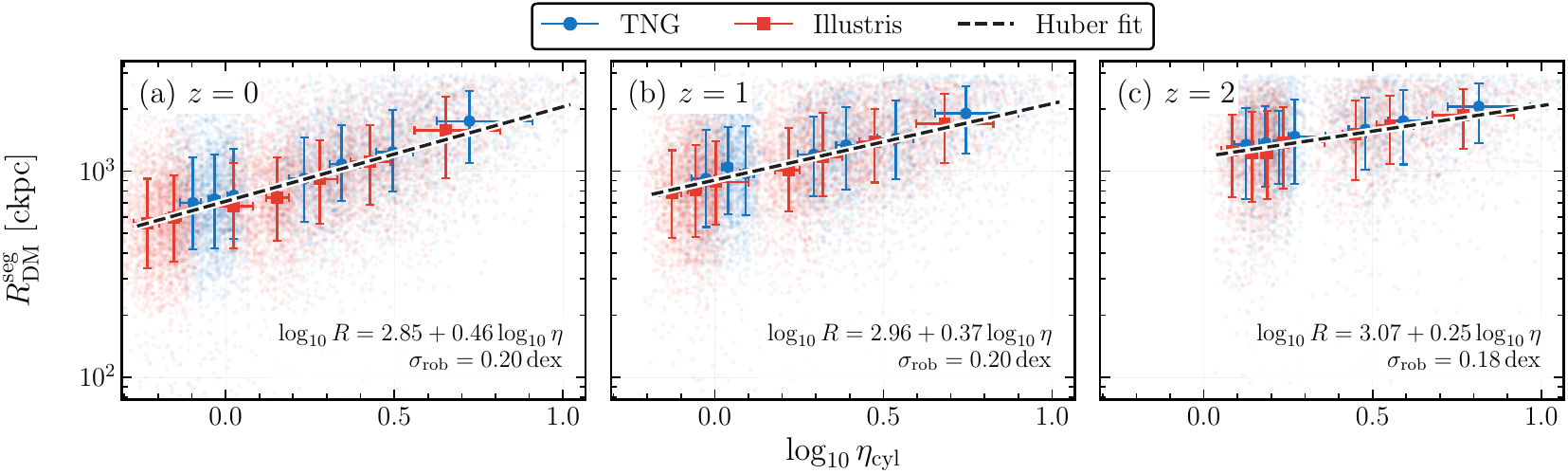}
\caption{Observational calibration of the DM filament width measured for Raw material around the geometric segment axis $\mathtt{AXIS}_{\mathtt{seg}}$, $R_{\rm DM}^{\rm seg} \equiv R_{\rm DM,raw}^{\rm seg}$, against the cylindrical tracer-galaxy count enhancement $\eta_{\rm cyl} = N_{\rm tr}/(\bar n_{\rm tr}\pi R_{\rm search}^2 L_{\rm seg})$ at $z=0$ (Panel a), $z=1$ (Panel b), and $z=2$ (Panel c). Faint background points show individual filament segments from the full TNG (blue) and Illustris (red) catalogs with $N_{\rm tr} > 0$ and a valid $R_{\rm DM}^{\rm seg}$ measurement. Filled blue circles (TNG) and red squares (Illustris) indicate medians in equal-count $\eta_{\rm cyl}$ bins, with horizontal and vertical error bars spanning the 16th--84th percentile ranges. Black dashed lines show the joint equal-weighted Huber power-law fits, with the best-fit relation and MAD-scaled robust residual scatter $\sigma_{\rm rob}$ annotated in each panel.}
\label{fig:galaxy-count-width-proxy}
\end{figure*}

Figure~\ref{fig:galaxy-count-width-proxy} calibrates the DM width measured for Raw material around the geometric segment axis, $R_{\rm DM}^{\rm seg}\equiv R_{\rm DM,raw}^{\rm seg}$, against the cylindrical tracer-galaxy count enhancement, $\eta_{\rm cyl}$ (Equation~\ref{eq:fil19-count-enhancement}), at $z=0$, 1, and 2. The width-proxy samples include segments from both simulations with $N_{\rm tr}>0$ and valid width measurements. At all three redshifts, the binned medians for TNG (blue circles) and Illustris (red squares) follow a consistent positive power-law relation, indicating that greater tracer-galaxy enhancements correspond to wider DM cross-sections. The joint, equally weighted Huber regressions (black dashed lines) give
\begin{equation}
\log_{10}(R_{\rm DM}^{\rm seg}/\mathrm{ckpc}) = 2.85 + 0.459\log_{10}\eta_{\rm cyl}
\end{equation}
 at $z=0$, 

\begin{equation}
\log_{10}(R_{\rm DM}^{\rm seg}/\mathrm{ckpc})=2.96 + 0.371\log_{10}\eta_{\rm cyl}
\end{equation}
at $z=1$, and 

\begin{equation}
\log_{10}(R_{\rm DM}^{\rm seg}/\mathrm{ckpc})=3.07 + 0.247\log_{10}\eta_{\rm cyl}
\end{equation}
at $z=2$. The corresponding MAD-scaled robust residual scatters are $\sigma_{\rm rob}=0.199$, $0.201$, and $0.183\,\mathrm{dex}$, implying an uncertainty of a factor of $\sim1.5$--$1.6$ for individual segments. The calibration is restricted to segments whose DM density profiles reach the cosmic mean within $R_{\rm search}=2\,h^{-1}\,\mathrm{cMpc}$. Since only $14\%$--$26\%$ of segments in the highest-$\eta_{\rm cyl}$ bin meet this criterion, the calibration is poorly constrained at the high-enhancement end.

\section{Discussion}
\label{sec:discussion}

\subsection{Characteristic filament width from DM profiles}
\label{sec:baryon_disc}

In this work, following \citet{YangEtAl2025}, we define $R_{\rm DM}$ as the radius at which the annular DM density first falls to the cosmic mean. Our one-to-one matched comparison (Figure~\ref{fig:paired-raw-widths}) shows that this definition yields highly consistent widths for the same underlying filament segments, with median differences of only $0.009$--$0.013\,\mathrm{dex}$ between Illustris and TNG at $z=0$, 1, and 2. The pair-to-pair scatter is also modest, with half-widths of the 16th--84th percentile intervals of $0.06$--$0.09\,\mathrm{dex}$.

\citet{BaheJablonka2025} similarly found consistent population-level filament-width distributions in EAGLE and TNG100 at $z=0$, despite substantial filament-to-filament scatter (their Figure~7). They identified filaments using DM and defined their widths as the radii where the median density profiles fall to twice the local background density, a higher threshold than our cosmic-mean criterion. Because their filament catalogs were constructed independently in separate simulation volumes, their comparison tests population-level consistency rather than the response of individual matched filaments to different feedback models.

Previous studies have also demonstrated the self-similarity of filament density profiles after rescaling by a characteristic width. \citet{ZhuZhangFeng2021,YangEtAl2025} used the local segment width and showed that the rescaled profiles follow a generalized $\beta$-model, while \citet{XuEtAl2026} used the virial radii of endpoint halos to rescale DM profiles and found near-universal profiles over a broad radial range. Extending these findings, we show that scaling by the local DM width brings the outer DM density profiles into agreement across width groups in both simulations. The outer gas profiles also converge at $z=1$ and 2, whereas residual differences remain at $z=0$. In both components, the density rises sharply toward the filament center around the characteristic width.

Together, these results establish the DM density threshold as a robust basis for defining characteristic filament widths, with limited sensitivity to baryonic feedback. The resulting width also provides a physically motivated scale for comparing filament density profiles across different structures and feedback models.

\subsection{Constraining baryonic physics with filament observations}

In TNG300-1 at $z=0$, \citet{GalarragaEspinosaEtAl2022} found that cosmic filaments are baryon-depleted in their cores ($\lesssim0.7\,\mathrm{Mpc}$) but slightly baryon-enhanced at larger radii relative to the cosmic baryon fraction, demonstrating that gas does not simply trace DM with a constant ratio \citep[see also][]{GalarragaEspinosaEtAl2021} for the multiphase thermal structure of TNG filaments. Our paired Illustris--TNG comparison further reveals how the gas-to-DM radial distribution differs between the two feedback models in the same local environments. These differences in gas density, temperature, and thermal pressure persist with nearly unchanged amplitudes at low redshift even after excluding material bound to FoF halos with $M_{\rm halo}>10^{10}\,M_\odot$.

This persistence shows that the thermodynamic differences extend beyond halos into the diffuse gas along filament spines and outskirts, consistent with previous findings that feedback in Illustris and TNG modifies circumgalactic and intergalactic gas well beyond halo virial radii \citep{HaiderEtAl2016,KauffmannEtAl2019}. In particular, the lower central gas density and elevated temperature and thermal pressure extending to $r\sim2\,\mathrm{cMpc}$ in Illustris are consistent with its more ejective feedback, which heats and redistributes gas on megaparsec scales. However, stellar winds, AGN feedback, chemical yields, magnetohydrodynamics, and minor cosmological differences all vary simultaneously between the two simulations. Our paired profiles therefore capture the combined effects of these model differences rather than isolating the contribution of any individual physical ingredient.

More broadly, understanding how baryonic feedback redistributes matter across different scales remains a major challenge in galaxy formation and cosmology. Recent observational comparisons highlight tensions between the successes of existing models: TNG reproduces galaxy properties, such as the optical color bimodality, better than Illustris \citep{NelsonEtAl2018}, whereas the more ejective feedback model in Illustris better matches the extended extrahalo gas profiles inferred from some kSZ measurements (e.g. \citealt{HadzhiyskaEtAl2025LRG}). Rather than establishing one model as universally preferable, this tension suggests that galaxy formation models may require a more balanced interplay between stellar and black-hole feedback to regulate star formation within halos while redistributing gas over megaparsec scales. Testing this possibility will require controlled simulation suites that vary stellar-wind and AGN feedback prescriptions independently, alongside joint comparisons with galaxy populations, gas in groups and clusters, and multi-wavelength observations of cosmic filaments.

The close agreement in $R_{\rm DM}$ between Illustris and TNG at $z=0$--$2$, despite their strong differences in low-redshift gas density and thermal pressure, makes cosmic filaments a promising probe of baryonic feedback on megaparsec scales. Observationally, galaxy redshift surveys can group filament segments by their tracer-galaxy count enhancement, $\eta_{\rm cyl}$, to estimate their $R_{\rm DM}^{\rm seg}$ about the geometric segment axes using Equation~\ref{eq:fil19-width-proxy}, calibrated against survey-matched mock catalogs that account for tracer depth, projection, and redshift-space effects (Appendix~\ref{app:tracer_counts}). Stacked weak gravitational lensing can then constrain the underlying total matter profiles \citep{EppsHudson2017}, enabling comparisons of gas properties across filaments with similar structural scales.

Combining complementary gas probes can help distinguish feedback-driven gas redistribution from heating. Redistribution without substantial heating would flatten the radial free-electron column-density profile relative to the DM profile, whereas additional heating would alter the thermal pressure relative to the electron column density. Joint measurements of the tSZ effect \citep{deGraaffEtAl2019,2026JCAP...02..065L}, electron-density tracers such as kSZ stacking (requiring line-of-sight velocity reconstruction) and localized FRB dispersion measures \citep{MoEtAl2025}, and soft X-ray emission sensitive to gas density, temperature, and metallicity \citep{TanimuraEtAl2022,ZhangEtAl2024} can therefore provide stronger constraints than any single probe. Recent DESI$\times$ACT kSZ stacking along cosmic filaments \citep{HadzhiyskaEtAl2025Fil} demonstrates the feasibility of detecting gas associated with the cosmic web, although it probes the anisotropic gas distribution around galaxies relative to projected filaments rather than the three-dimensional radial profiles considered here. Finally, 21\,cm observations can probe the complementary atomic phase, but separating emission from embedded galaxies and truly diffuse intergalactic neutral gas will be essential for interpreting filament $\mathrm{H\,I}$ signals.

\subsection{A dip in the high-redshift gas metallicity profile}
\label{sec:metal_results}

\begin{figure*}[!tp]
\centering
\includegraphics[width=\textwidth,height=.69\textheight,keepaspectratio]{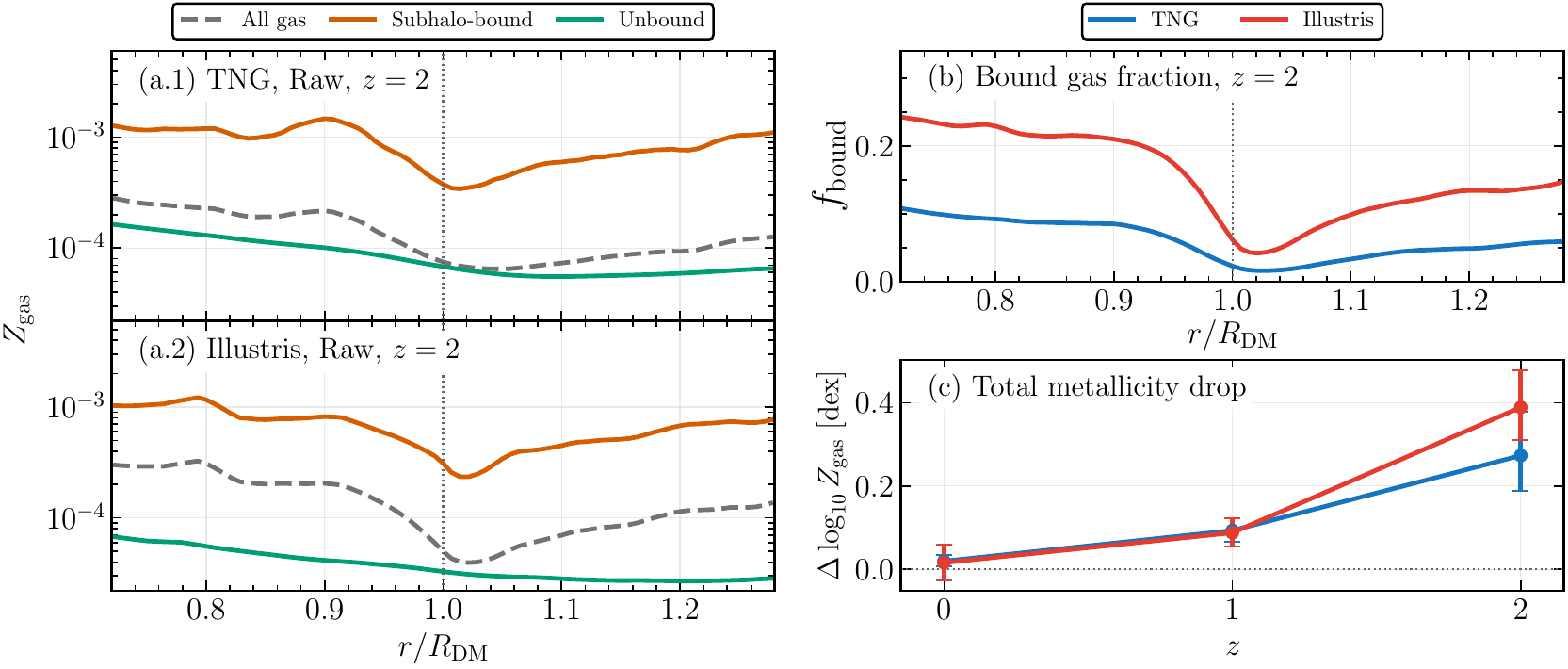}
\caption{Decomposition of the gas metallicity drop near $r/R_{\rm DM} = 1$ across strictly matched filament segments. Panels (a.1) and (a.2) show the $z=2$ sample-wide mass-weighted mean gas metallicity profiles $Z_{\rm gas} = \sum M_Z / \sum M_{\rm gas}$ (in absolute mass-fraction units) for TNG and Illustris, respectively, comparing all Raw gas (All gas, gray dashed curves) with gas gravitationally bound to any \texttt{SUBFIND} subhalo (Subhalo-bound, orange solid curves) and the remaining ambient gas (Unbound, green solid curves). In all radial panels, transverse radius $r$ is measured from the Raw gas mass axis $\mathtt{AXIS}_{\mathtt{mass}}$ and normalized by each segment's Raw DM mass-axis width $R_{\rm DM}$. Panel (b) shows the radial profile of the sample-wide subhalo-bound gas mass fraction $f_{\rm bound} = \sum M_{\rm gas,bound} / \sum M_{\rm gas}$ at $z=2$ for TNG (blue) and Illustris (red). Vertical dotted lines in Panels (a.1), (a.2), and (b) mark $r/R_{\rm DM} = 1$. Panel (c) shows the total metallicity drop $\Delta\log_{10} Z_{\rm gas}$ at $r/R_{\rm DM} = 1$ as a function of redshift ($z=0, 1,$ and $2$), defined as the inner-minus-outer intercept at $r/R_{\rm DM} = 1$ from piecewise log-linear fits to the All-gas profile over $0.72 \le r/R_{\rm DM} \le 1.28$ ($2280$, $2163$, and $1555$ matched pairs with complete radial coverage across this window at $z=0, 1,$ and $2$, respectively). Error bars indicate 95\% bootstrap confidence intervals.}
\label{fig:metallicity-composition}
\end{figure*}

Figure~\ref{fig:raw-width-tiers} shows a pronounced dip in the Raw gas metallicity profiles around $r_{\rm gas}/R_{\rm DM}\sim1$ at $z=2$ in both simulations. This feature weakens toward lower redshift. To investigate its origin, Figure~\ref{fig:metallicity-composition} separates the gas in the strictly matched filament sample into Subhalo-bound and Unbound components. In both simulations, the bound gas is roughly an order of magnitude more metal-rich than the unbound gas. Around $r_{\rm gas}/R_{\rm DM}\sim1$, however, it becomes both less abundant and less enriched. Its contribution to the total gas mass decreases from $\sim11\%$ in the inner region to $\sim2\%$ near this radius in TNG, and from $\sim24\%$ to $\sim4\%$ in Illustris. By comparison, the metallicity of the unbound gas declines more gradually. This changing mixture of bound and unbound gas therefore accounts for the pronounced dip in the Raw profiles and its weakening in the halo-excluded profiles.

At $z=2$, the fitted metallicity drops are $0.273\,\mathrm{dex}$ in TNG and $0.389\,\mathrm{dex}$ in Illustris. However, the 95\% confidence interval for their difference (Illustris minus TNG), $[-0.011,+0.231]\,\mathrm{dex}$, includes zero, indicating no statistically significant difference in the strength of the transition. The dip is therefore a common feature of both simulations. Since metallicity does not enter the density-based definition of $R_{\rm DM}$, the coincidence of this feature with this characteristic DM scale provides an additional indication that $R_{\rm DM}$ is a meaningful reference scale for the distribution of filament gas. The metallicity drop weakens to $\sim0.09\,\mathrm{dex}$ in both simulations at $z=1$ and $\sim0.02\,\mathrm{dex}$ at $z=0$. This evolution may reflect the cumulative enrichment and redistribution of metals by stellar and AGN-driven outflows, which could progressively smooth the radial metallicity profiles in cosmic filaments at later times.

\section{Conclusions}
\label{sec:conclusions}

We compare galaxy-traced cosmic filaments in Illustris and TNG at $z=0$, 1, and 2, using matched segments to examine differences in structure and gas properties. Our main findings are as follows.

\begin{enumerate}
\item The DM density profiles and characteristic widths agree closely between the two simulations. Rescaling radii by the DM width, $R_{DM}$, defined as the radius where the dark matter density first falls below the cosmic mean, reveals approximate self-similarity in the outer DM profiles at all three redshifts and in the outer gas profiles at $z=1$ and 2.

\item Gas properties diverge increasingly toward low redshift. TNG retains more gas in filament interiors, whereas Illustris has hotter gas and higher thermal pressures. These differences persist after excluding material bound to massive halos, showing that the effects extend into the diffuse filament environment.

\item Stellar distributions and gas enrichment also differ between the models. Metallicity differences depend on radius and redshift. At high redshift, both simulations show a metallicity dip when gas bound to halos is included, associated with a decreasing contribution from enriched gas bound to subhalos. At $z=0$, Illustris contains more neutral hydrogen but less total gas per unit filament length within the same aperture. Its enhanced neutral content mainly reflects larger reservoirs in embedded subhalos.

\item The DM filament widths, $R_{DM}$, can be estimated by galaxy counts, connecting observed galaxy distributions with the underlying filament structure.
\end{enumerate}

These results support cosmic filaments as probes of baryonic feedback. Combining galaxy tracers with complementary matter and gas observations can help test feedback models on megaparsec scales.

\begin{acknowledgments}
This work is supported by the National Natural Science Foundation of China (NFSC) through grant 12595314, by the National SKA Program of China (grant Nos. 2025SKA0150100 and 2025SKA0150104), and by the China Manned Space Program through its Space Application System. We thank Dr.~Xu-Hui Cheng from Sun Yat-sen University for helpful assistance with data visualization. We acknowledge the Beijing Super Cloud Center (BSCC) and Beijing Beilong Super Cloud Computing Co., Ltd. (\url{http://www.blsc.cn/}) for providing HPC resources that have significantly contributed to the research results presented in this paper.
\end{acknowledgments}

\software{\texttt{DisPerSE} \citep{Sousbie2011}}

\section*{Data Availability}
The Illustris-1 and TNG100-1 simulation data are publicly available through the Illustris (\url{https://www.illustris-project.org/}) and IllustrisTNG (\url{https://www.tng-project.org/}) data releases, respectively. The derived filament catalogs and radial profile products analyzed in this work are available from the corresponding author upon reasonable request.

\clearpage
\appendix

\section{Axis offsets and the impact of radial truncation}
\label{app:centering_support}
\label{app:support}

\begin{figure*}[!tp]
\centering
\includegraphics[width=\textwidth,height=.69\textheight,keepaspectratio]{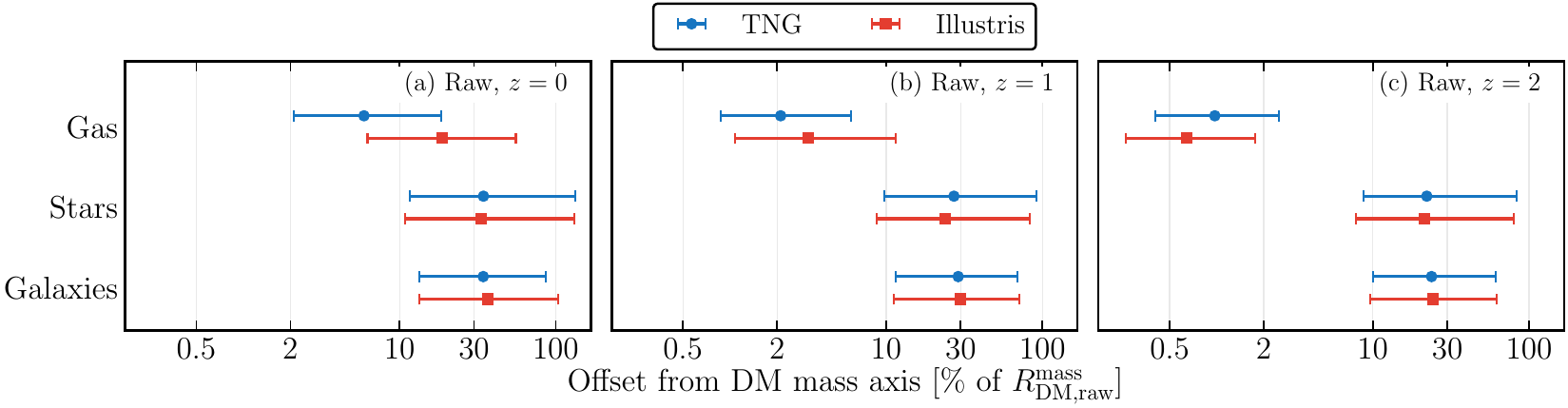}
\caption{Transverse offsets of the gas, stellar, and tracer-galaxy centroids (top to bottom) from the Raw DM mass axis for strictly matched segments at $z=0$ (a), 1 (b), and 2 (c). Gas and stellar centroids are mass-weighted; stellar centroids exclude wind particles. The galaxy centroid is the number-weighted mean position of $M_\star>10^9\,M_\odot$ tracers in the source cylinder. Offsets are expressed as percentages of each segment's Raw DM width. Blue circles and red squares show TNG and Illustris medians, with horizontal bars spanning the 16th--84th percentiles. Both members of each contributing pair have valid Raw DM widths. The Stars comparison additionally requires physical stellar centroids in both members, yielding $2519$, $2558$, and $2021$ common pairs at $z=0$, 1, and 2, respectively.}
\label{fig:mass-axis-offsets}
\end{figure*}

Figure~\ref{fig:mass-axis-offsets} compares gas, stellar, and tracer-galaxy centroid offsets from the Raw DM mass axis in the strictly matched sample. Gas and stellar centroids are mass-weighted, with wind particles excluded from the stellar centroids. The tracer-galaxy centroid gives every galaxy equal weight. A small number of galaxies can shift this centroid away from the DM axis, while a massive galaxy can pull the stellar mass centroid toward one side. The median stellar offsets are $34.5\%$ in TNG and $33.2\%$ in Illustris at $z=0$, decreasing to $22.2\%$ and $21.5\%$, respectively, at $z=2$. All offsets are measured from the DM mass axis, rather than the geometric segment axis.

\begin{figure*}[!tp]
\centering
\includegraphics[width=\textwidth,height=.69\textheight,keepaspectratio]{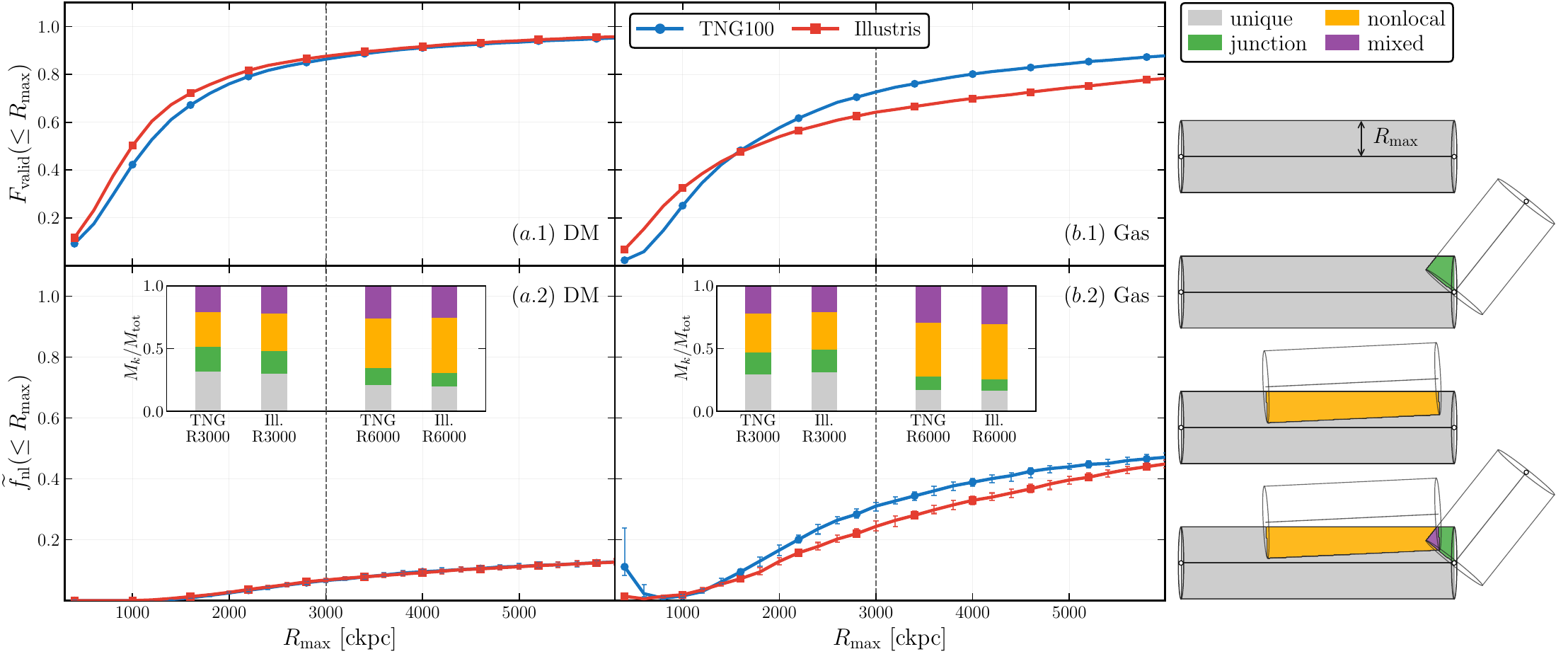}
\caption{Trade-off between width-crossing completeness and non-local mass sharing as a function of the maximum admitted crossing radius at $z=0$. Holding each segment's Raw mass axis fixed, radial profiles are extended out to $6000\,\mathrm{ckpc}$, with vertical dashed lines marking the $3000\,\mathrm{ckpc}$ fiducial reference. Panels (a.1) and (b.1) show the fraction of catalog segments achieving a valid downward density crossing at or below the cutoff radius for DM and gas, respectively. Panels (a.2) and (b.2) show the segment-median non-local mass fraction $\widetilde f_{\rm nl}$ (with 68\% bootstrap confidence intervals), defined as $f_{\rm nl} = (M_{\rm nonlocal} + M_{\rm mixed})/M_{\rm total}$ to encompass all mass contaminated by unrelated filaments. Inset stacked bars show the sample-wide mass distribution across the four mutually exclusive categories schematized in the right panel: unique mass (gray), junction-only mass (green), nonlocal-only mass (orange), and mixed mass (purple).}
\label{fig:radial-support-id-topology}
\end{figure*}

Some segment profiles remain above the cosmic mean across the fiducial radial range ($2\,h^{-1}\,\mathrm{cMpc}$, $\approx 3000\,\mathrm{ckpc}$), preventing their widths from being measured. Extending this range recovers additional first crossings but risks including matter from neighboring filaments. Figure~\ref{fig:radial-support-id-topology} quantifies this trade-off at $z=0$. We fix each segment's Raw component mass axis and extend the particle and gas-cell extraction to $6000\,\mathrm{ckpc}$, varying the maximum allowed first-crossing radius. As shown in Panels (a.1) and (b.1), increasing this cutoff from $3000$ to $6000\,\mathrm{ckpc}$ raises the fraction of catalog segments with valid widths from $86\%$ to $95\%$ for TNG DM ($88\%$ to $96\%$ for Illustris DM), and from $73\%$ to $88\%$ for TNG gas ($64\%$ to $78\%$ for Illustris gas).

However, Panels (a.2) and (b.2) of Figure~\ref{fig:radial-support-id-topology} show that this gain in completeness comes at the cost of substantial contamination from unrelated neighboring structures. Within the single snapshot at $z=0$, we track exact particle and gas-cell IDs across all catalog segments and partition the enclosed cylinder mass into four mutually exclusive categories (schematized in the right panel): (1) mass unique to the target segment ($M_{\rm unique}$); (2) mass shared only with topologically connected segments at the same junction ($M_{\rm junction}$); (3) mass shared only with unrelated external filaments ($M_{\rm nonlocal}$); and (4) mass simultaneously overlapping both connected and unrelated filaments ($M_{\rm mixed}$). Because both the third and fourth categories represent overlap with unrelated structures, their sum defines each segment's total non-local contamination fraction, $f_{\rm nl} = (M_{\rm nonlocal} + M_{\rm mixed})/M_{\rm total}$. As the cutoff radius extends from $3000$ to $6000\,\mathrm{ckpc}$, the segment-median contamination $\widetilde f_{\rm nl}$ doubles from $\sim 0.07$ to $0.13$ for DM, and surges from $0.24$--$0.31$ to nearly half of all enclosed gas mass ($0.45$--$0.47$). Our fiducial extraction radius of $R_{\rm search} = 2\,h^{-1}\,\mathrm{cMpc}$  therefore captures over $85\%$ of DM and $\sim 70\%$ of gas crossings while limiting the additional contribution from unrelated structures.

\section{Profiles scaled by the Diffuse DM width}
\label{app:diffuse_tiers}

\begin{figure*}[!tp]
\centering
\includegraphics[width=\textwidth,height=.69\textheight,keepaspectratio]{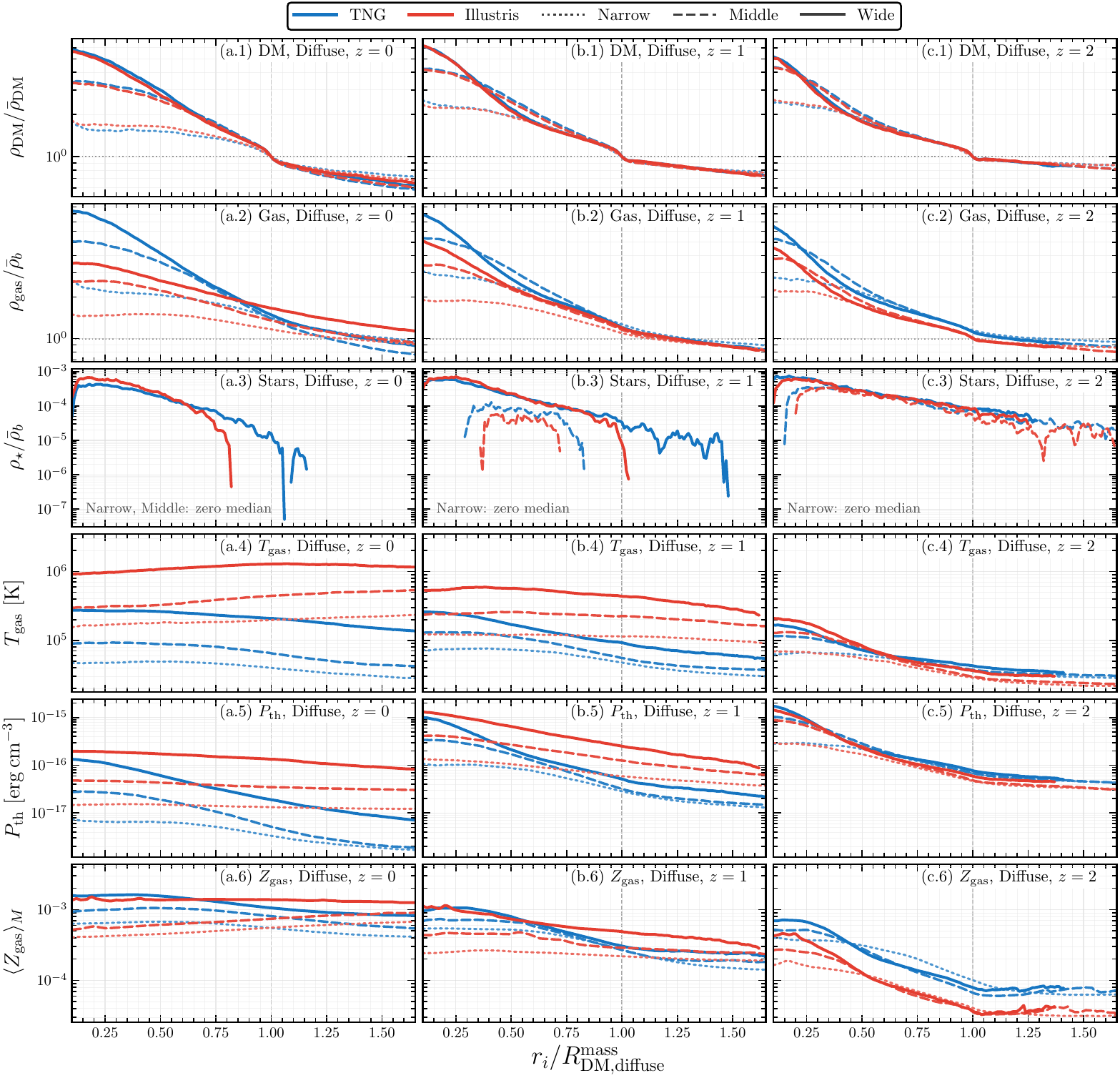}
\caption{Radial profiles of Diffuse filament properties (excluding material bound to FoF halos with $M_{\rm halo} > 10^{10}\,M_\odot$) rescaled by each segment's Diffuse DM mass-axis width $R_{\rm DM,diffuse}^{\rm mass}$ at $z=0, 1,$ and $2$. The panel layout, physical quantities, and plotting conventions are identical to Figure~\ref{fig:raw-width-tiers}, with transverse radius $r_i$ measured from each component's Diffuse mass axis $\mathtt{AXIS}_{\mathtt{mass}}$ and width tertiles (Narrow, Middle, and Wide) defined from the combined Diffuse DM width distribution at each redshift. The stellar row excludes wind particles, and both its mass and centroid retain the original FoF mask. In both simulations, the Narrow-group median stellar density is zero at every supported radius at all three redshifts; the Middle-group median is also zero throughout at $z=0$. True zero densities enter the medians, while zero medians are omitted from the logarithmic curves.}
\label{fig:diffuse-width-tiers}
\end{figure*}

Figure~\ref{fig:diffuse-width-tiers} shows filament profiles rescaled by the DM width measured from the halo-excluded matter distribution, $R_{\rm DM,diffuse}^{\rm mass}$. Following Section~\ref{sec:width_method}, we divide the full segment samples at each redshift into Narrow, Middle, and Wide groups based on this width. The corresponding boundaries are $674.50$ and $1088.23\,\mathrm{ckpc}$ at $z=0$, $862.55$ and $1341.11\,\mathrm{ckpc}$ at $z=1$, and $1099.44$ and $1661.78\,\mathrm{ckpc}$ at $z=2$.

As in Section~\ref{sec:width_tiers}, the DM profiles agree closely between the simulations, whereas the gas profiles show notable differences. The Diffuse DM profiles of all three width groups converge tightly near and beyond $r_i/R_{\rm DM,diffuse}^{\rm mass}\approx1$ at all redshifts. The Diffuse gas profiles show similar outer convergence at $z=1$ and 2, with some residual spread at $z=0$. Metallicity differences depend on radius and width group: in the Wide group, Illustris is more enriched than TNG beyond the DM width at $z=0$ and 1, but less enriched at $z=2$ (sixth row). At $z=2$, the metallicity drops across the three width groups are $0.10$--$0.33\,\mathrm{dex}$ in TNG and $0.20$--$0.48\,\mathrm{dex}$ in Illustris for Raw material, but only $\sim0.03$--$0.06\,\mathrm{dex}$ for Diffuse material. This weaker dip supports the interpretation that metal-rich, subhalo-bound gas contributes to the Raw-profile dip (Figure~\ref{fig:metallicity-composition}).

\section{Cumulative tracer counts around matched segments and proxy sensitivity to survey depth}
\label{app:tracer_counts}

\begin{figure*}[!tp]
\centering
\includegraphics[width=\textwidth,height=.69\textheight,keepaspectratio]{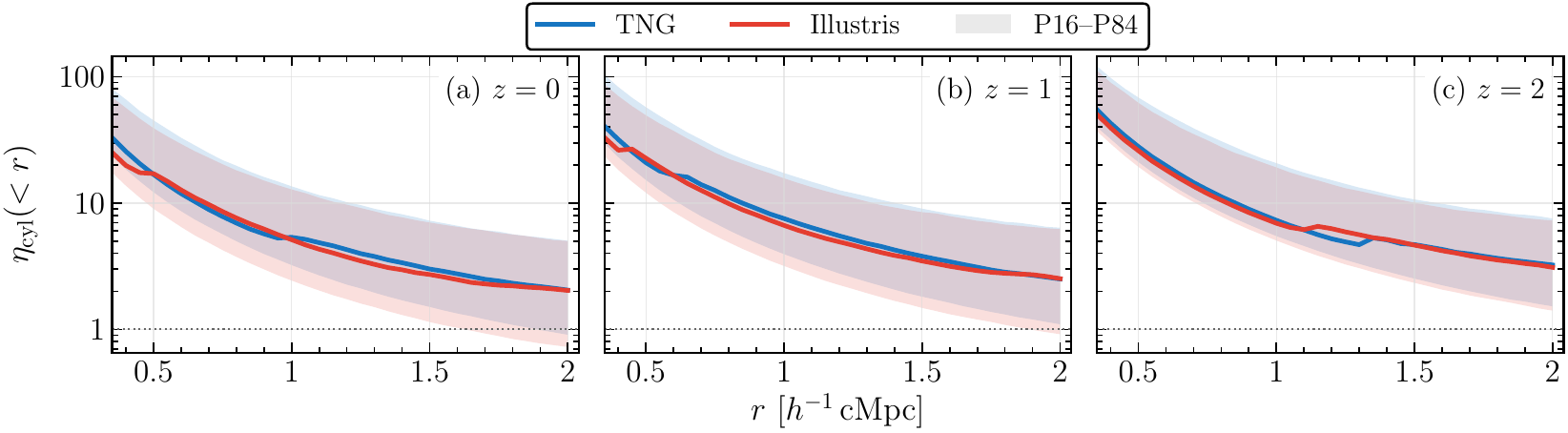}
\caption{Cumulative tracer-galaxy number density enhancement $N_{\rm tr}(<r)/(\bar n_{\rm tr}\pi r^2 L_{\rm seg})$ around the geometric segment axis $\mathtt{AXIS}_{\mathtt{seg}}$ for strictly matched filament segment pairs at $z=0$ (Panel a), $z=1$ (Panel b), and $z=2$ (Panel c). The sample includes all strictly matched pairs in which both segments host at least one $M_\star > 10^9\,M_\odot$ tracer galaxy within $R_{\rm search} = 2\,h^{-1}\,\mathrm{cMpc}$, with true zero counts retained at smaller radii. Blue and red solid curves show the segment medians for TNG and Illustris, shaded bands span the 16th--84th percentile ranges, and horizontal dotted lines mark the cosmic mean expectation of unity.}
\label{fig:matched-tracer-radial-counts}
\end{figure*}

Figure~\ref{fig:matched-tracer-radial-counts} compares the cumulative radial number density enhancement of galaxies with $M_\star > 10^9\,M_\odot$ , $N_{\rm tr}(<r)/(\bar n_{\rm tr}\pi r^2 L_{\rm seg})$, measured around the geometric segment axis $\mathtt{AXIS}_{\mathtt{seg}}$ for strictly matched segment pairs at $z=0, 1,$ and $2$. A matched pair is included in this comparison if both members contain at least one tracer galaxy within the outer extraction radius $R_{\rm search} = 2\,h^{-1}\,\mathrm{cMpc}$. Across the entire radial profile at all three redshifts, the normalized cumulative tracer enhancements in TNG and Illustris agree remarkably closely: within the full cylinder ($r = 2\,h^{-1}\,\mathrm{cMpc}$), tracer galaxies are strongly concentrated around filaments at $\eta_{\rm cyl} \approx 2.0$--$3.2$ times the cosmic mean background density, with TNG and Illustris agreeing within a few percent (median enhancements of $2.05$ versus $2.03$ at $z=0$, $2.50$ versus $2.52$ at $z=1$, and $3.24$ versus $3.10$ at $z=2$). This tight cross-simulation consistency provides the physical foundation for the observational filament width estimator in Section~\ref{sec:proxy_results}.

Finally, we test the sensitivity of this observational filament width estimator to the galaxy stellar threshold. In Section~\ref{sec:proxy_results} (Figure~\ref{fig:galaxy-count-width-proxy}), using our fiducial $M_\star > 10^9\,M_\odot$ tracer sample, the joint Huber power-law fits yielded slopes of $0.459, 0.371,$ and $0.247$ at $z=0, 1,$ and $2$, with a robust residual scatter of $\sigma_{\rm rob} = 0.18$--$0.20\,\mathrm{dex}$. Repeating the calibration on the same common segment samples ($12956$, $11667$, and $6816$ segments at $z=0, 1,$ and $2$) using all resolved subhalos without the $M_\star > 10^9\,M_\odot$ threshold increases tracer counts per segment and suppresses Poisson counting noise. Consequently, the power-law relation steepens to $\log_{10}(R_{\rm DM,raw}^{\rm seg}/\mathrm{ckpc}) = 2.88 + 0.54\log_{10}\eta_{\rm cyl}^{\rm all}$ at $z=0$, $2.93 + 0.59\log_{10}\eta_{\rm cyl}^{\rm all}$ at $z=1$, and $3.01 + 0.59\log_{10}\eta_{\rm cyl}^{\rm all}$ at $z=2$, while the robust residual scatter decreases to $\sigma_{\rm rob} = 0.14$--$0.16\,\mathrm{dex}$ ($0.156, 0.154,$ and $0.136\,\mathrm{dex}$ at $z=0, 1,$ and $2$). In practical observational applications, Equation~(\ref{eq:fil19-width-proxy}) should therefore be calibrated using mock galaxy catalogs matched to the specific completeness threshold of the target survey.

\clearpage\bibliography{main}
\bibliographystyle{aasjournalv7}

\end{document}